%% file: main_arxiv.tex
\documentclass[11pt,letterpaper]{article}

\usepackage[margin=1in]{geometry}

\input{preamble_arxiv_style.tex}

\usepackage{pgfplots}
\usepackage{tikz}
\usetikzlibrary{calc}
\usepgfplotslibrary{groupplots}
\pgfplotsset{compat=1.18}

\usepackage{titlesec}

\titleformat{\paragraph}[runin]
  {\normalfont\normalsize\bfseries}
  {}
  {0pt}
  {}

\titlespacing*{\paragraph}
  {0pt}
  {1.5ex plus 0.5ex minus .2ex}
  {1em}

\usepackage{hyperref}
\hypersetup{
    colorlinks=true,
    linkcolor=blue,
    citecolor=red,
    urlcolor=blue
}

\title{The Role of Dependence in Locally Private
Multi-Sampling}

\makeatletter
\def\blfootnote{\gdef\@thefnmark{}\@footnotetext}
\makeatother

\author{
Shahab Asoodeh\thanks{S. Asoodeh is with the Department
of Computing and Software, McMaster University, Canada,
and the Vector Institute (email: \textcolor{blue}{asoodeh@mcmaster.ca}).}
}

\date{}

\begin{document}

\onecolumn

\maketitle
\begin{abstract}
Locally private sampling has emerged as a powerful framework for generating representative samples from an input distribution $P$ while protecting $P$ under local differential privacy (LDP). We extend this framework from single-sampling to multi-sampling, where an $\eps$-LDP $m$-sampler generates $m$ samples whose joint distribution approximates $P^{\otimes m}$ in total variation. We ask how much is gained by relaxing the independence requirement on the released samples. To this end, we compare independent $m$-samplers, obtained by independently repeating an $(\eps/m)$-LDP single-sampler, with jointly designed $\eps$-LDP $m$-samplers that allow dependence. We derive exact minimax risks for independent $m$-samplers under arbitrary $f$-divergences and uncover three distinct regimes in which dependence improves \textit{sampling complexity}, defined as the largest achievable $m$ at a prescribed TV accuracy and privacy budget $\eps$. For distributions on a fixed alphabet of size $k$, dependence transforms the sublinear sampling complexity $\Theta(\eps/\log\eps)$ into the exponential complexity $\exp(2\eps/(k-1)+O(1))$. This optimal scaling is achieved by a construction based on normalized maximum likelihood, revealing a connection between private sampling and universal source coding. For continuous distributions with densities $p$ satisfying $c_1h\le p\le c_2h$ for a fixed reference density $h$ and constants $0\le c_1<1<c_2<\infty$, we develop a joint clipping construction that attains the exact minimax TV risk. When $c_1=0$, dependence increases sampling complexity from $\Theta(\eps/\log\eps)$ to $\Theta(\eps)$, yielding a logarithmic-factor improvement. When $c_1>0$, both sampling complexities grow linearly with $\eps$, but dependence strictly improves the leading constant. Experiments on the Adult dataset further demonstrate that dependent sampling can improve downstream prediction and classification compared with independent sampling and user-level LDP histogram estimation, particularly at larger privacy budgets.
\end{abstract}

\section{Introduction}
Generating synthetic samples that faithfully represent a sensitive data distribution is a fundamental problem in privacy-preserving statistics and machine learning. In many applications, the objective is not to estimate the underlying distribution explicitly, but rather to release representative samples for exploratory analysis, software debugging, model evaluation, or downstream learning. This distinction has motivated a growing literature on \textit{private sampling} and synthetic data generation \cite{NEURIPS2021_f2b5e92f,park2024exactly,Lin2024DPSDA,Tran2026TabPE,NEURIPS2023_f4eaa4b8,kamath_sampling,tasnim2025reveal,MultiSampling,gaussianmultisampling}. A natural question is how many statistically faithful samples can be generated under a prescribed privacy guarantee.

We study this question in a setting where a user has access to a probability distribution $P$, representing, for example, the empirical distribution of a local dataset or a generative model maintained on the user's device. The user wishes to release $m$ synthetic samples whose joint distribution closely approximates $P^{\otimes m}$, the joint distribution of $m$ independent samples from $P$, while protecting privacy of $P$. In the absence of privacy constraints, the natural procedure is simply to generate $m$ independent samples from $P$. Such a procedure, however, can reveal sensitive information about the input distribution. Our objective is therefore to design a sampler that approximates $P^{\otimes m}$ while satisfying local differential privacy (LDP).

In this work, we initiate the study of \textit{locally private multi-sampling} as a theoretical framework for this task. Let $\calX$ be a data space, and let $\calP\subseteq\calP(\calX)$ be a prescribed class of probability distributions on $\calX$. An $m$-sampler is a Markov kernel $\sM^{(m)}:\calP\to\calP(\calX^m)$ that maps an input distribution $P\in\calP$ to the joint distribution $\sM_P^{(m)}$ of $m$ released samples $Y^m=(Y_1,\ldots,Y_m)$. We say that the sampler is $\eps$-locally differentially private ($\eps$-LDP) if
\begin{equation}\label{eq:defLDP_Intro}
\sM_P^{(m)}(A)\le e^\eps\sM_{P'}^{(m)}(A),
\end{equation}
for every $P,P'\in\calP$ and every measurable $A\subseteq\calX^m$.
We measure sampling accuracy by the total variation (TV) distance between the joint output distribution $\sM_P^{(m)}$ and the target distribution $P^{\otimes m}$. Accordingly, the minimax TV risk of locally private multi-sampling is defined as
\begin{equation}\label{eq:intro-minimax}
\calR_m(\eps,\calP)\coloneqq\inf_{\sM^{(m)}\in\calM_\eps^{(m)}(\calP)}\sup_{P\in\calP}\tv(\sM_P^{(m)},P^{\otimes m}),
\end{equation}
where $\calM_\eps^{(m)}(\calP)$ denotes the class of $\eps$-LDP $m$-samplers over $\calP$. By the data processing inequality, if $\calR_m(\eps,\calP)<\alpha$, then there exists an $\eps$-LDP $m$-sampler under which the distribution of any statistic computed from the released samples differs from its distribution under $P^{\otimes m}$ by at most $\alpha$ in TV, uniformly over $P\in\calP$.
This motivates the notion of \textit{sampling complexity}: for a prescribed accuracy level $\alpha\in(0,1)$ and privacy budget $\eps\ge0$, what is the largest release size for which the minimax TV risk is at most $\alpha$? Formally, we define
$$m_\eps^*(\alpha,\calP)\coloneqq\sup\{m\in\bbN:\calR_m(\eps,\calP)\le\alpha\}.$$
The formal problem formulation and related privacy--utility quantities are presented in Section~\ref{sec:formulation}.

The locally private sampling problem was introduced by \cite{husain2020local} for a \textit{single-sampler}, i.e., $m=1$, and subsequently studied in a minimax framework by Park et al.\ \cite{park2024exactly}. In particular, Park et al.\ characterized the exact minimax risks for finite alphabets and certain continuous distribution classes and identified single-samplers that are simultaneously minimax optimal for all $f$-divergences. These results provide a natural starting point for multi-sampling: given an $(\eps/m)$-LDP single-sampler $\sM$, one can apply it independently $m$ times to obtain an $\eps$-LDP $m$-sampler. We refer to such a construction as an \textit{independent $m$-sampler} and denote it by $\sM^{\otimes m}$, with output distribution $\sM_P^{\otimes m}$. The optimal single-samplers of \cite{park2024exactly} therefore give an immediate baseline for locally private multi-sampling.  
However, the minimax optimality of a single-sampler does not, by itself, imply the minimax optimality of its independent repetition. 

Importantly, independence is a property of this construction, not a requirement of our privacy or accuracy criteria. A general $m$-sampler may exploit dependence among the released samples while still closely approximating $P^{\otimes m}$. Whether this additional flexibility translates into a greater sampling complexity is the central question of this work:

\medskip
\noindent\textbf{Question:} \emph{How much can dependence improve the sampling complexity of locally private $m$-samplers compared with the best independent $m$-samplers, under the same privacy budget and TV accuracy requirement?}
\medskip

We answer this question for two fundamental distribution classes. The first is the full simplex $\calP([k])$ of probability distributions on a finite alphabet $[k]\coloneqq\{1,\ldots,k\}$. The second is a class of continuous distributions on $\bbR^d$ whose densities are bounded relative to a fixed reference density $h$. Specifically, for $0\le c_1<1<c_2<\infty$, we consider
$$\calP_{c_1,c_2,h}\coloneqq\{P\in\calP(\bbR^d):c_1h\le p\le c_2h\},$$
where $p$ denotes the density of $P$ with respect to Lebesgue measure and the inequalities hold almost everywhere. The restriction to bounded likelihood ratios is motivated by the single-sampling results of \cite{park2024exactly}, which show that if the input class contains infinitely many pairwise mutually singular distributions, the worst-case $f$-divergence of every $\eps$-LDP single-sampler attains its maximal possible value. In particular, allowing arbitrary densities on $\bbR^d$ leads to a trivial minimax characterization, whereas bounding the densities relative to a common reference density permits nontrivial privacy--utility tradeoffs. Our results show that the benefits of dependence differ substantially across these classes, yielding exponential, logarithmic-factor, and constant-factor improvements in sampling complexity.

\begin{table*}[t]
\centering
\caption{Sampling complexity of independent and dependent private multi-sampling for fixed TV accuracy $\alpha\in(0,1)$ as $\eps\to\infty$, where $\eta_0=\log(c_2/c_1)$ and $D_*<\eta_0$ is defined in \eqref{eq:dependent-continuous-Dstar}. Proposition~\ref{prop:continuous-positive-capacity} and Theorem~\ref{thm:dependent-continuous-capacity} provide \textit{second-order} asymptotics for the sampling complexity.}
\label{tab:intro-comparison}
\small
\setlength{\tabcolsep}{8pt}
\renewcommand{\arraystretch}{1.6}
\begin{tabular}{@{}lcc@{}}
\toprule
Input class & Independent $m$-samplers & Dependent $m$-samplers \\
\midrule
$\calP([k])$
& $\displaystyle(1+o(1))\frac{\eps}{\log\eps}$ (Cor.~\ref{cor:independent-capacity})
& $\displaystyle\exp\Big(\frac{2\eps}{k-1}+O(1)\Big)$ (Thm.~\ref{thm:dependent-discrete-capacity})\\
\midrule
$\calP_{0,c_2,h}$
& $\displaystyle(1+o(1))\frac{\eps}{\log\eps}$ (Cor.~\ref{cor:independent-continuous-zero-capacity})
& $\displaystyle\frac{\eps}{\log c_2}+O(1)$ (Cor.~\ref{cor:dependent-continuous-zero-capacity})\\
\midrule
$\calP_{c_1,c_2,h}$, $c_1>0$
& $\displaystyle\frac{\eps}{\eta_0}+O(\sqrt\eps)$ (Prop.~\ref{prop:continuous-positive-capacity})
& $\displaystyle\frac{\eps}{D_*}+O(\sqrt\eps)$ (Thm.~\ref{thm:dependent-continuous-capacity})\\
\bottomrule
\end{tabular}
\end{table*}

\subsection{Main Contributions}
Table~\ref{tab:intro-comparison} summarizes our main theoretical results that establish sharp asymptotic sampling complexities for different distribution classes and different regimes. 

\paragraph{Exact minimax risks of independent multi-sampling.}
We first characterize the minimax risks over all independent $m$-samplers for both $\calP([k])$ and $\calP_{c_1,c_2,h}$. In Theorems~\ref{thm:independent-f} and \ref{thm:independent-continuous-f}, we show that independently repeating the optimal $(\eps/m)$-LDP single-samplers of \cite{park2024exactly} is minimax optimal simultaneously for all $f$-divergences. Let $\calR_m^{\mathsf{iid}}(\eps,\calP)$ denote the minimax TV risk when the infimum in \eqref{eq:intro-minimax} is restricted to independent $m$-samplers, and let $m_\eps^{*,\mathsf{iid}}(\alpha,\calP)$ denote the corresponding sampling complexity. Theorems~\ref{thm:independent-f} establishes
$$\calR_m^{\mathsf{iid}}(\eps,\calP([k]))=1-\left(\frac{e^{\eps/m}}{e^{\eps/m}+k-1}\right)^m,$$
and Theorem~\ref{thm:independent-continuous-f} shows that the same expression holds for $\calP_{0,c_2,h}$ after replacing $k$ by $c_2$, despite the difference in the underlying data spaces. Consequently, for fixed accuracy $\alpha\in(0,1)$, the optimal independent sampling complexity in both settings is asymptotically $(1+o(1))\eps/\log\eps$.
When $c_1>0$, the behavior is different: the identity single-sampler is itself $\eta_0$-LDP, where $\eta_0\coloneqq\log(c_2/c_1)$. Thus, independent multi-sampling can achieve zero risk with privacy budget $m\eta_0$. By analyzing the exact minimax risk near this privacy threshold, we establish in Proposition~\ref{prop:continuous-positive-capacity} a second-order characterization of the sampling complexity, which in particular gives
\begin{equation}\label{eq:contribution02}
m_\eps^{*,\mathsf{iid}}(\alpha,\calP_{c_1,c_2,h})=\frac{\eps}{\eta_0}+O(\sqrt\eps).
\end{equation}

\paragraph{Exponential sampling complexity over finite alphabets.}
Our first main result for dependent multi-sampling establishes a fundamentally different scaling of the sampling complexity over finite alphabets. For every fixed $k\ge2$ and $\alpha\in(0,1)$, Theorem~\ref{thm:dependent-discrete-capacity} shows that
\begin{equation}\label{eq:contribution11}
m_\eps^*(\alpha,\calP([k]))=\exp\Big(\frac{2\eps}{k-1}+O(1)\Big).
\end{equation}
Thus, by allowing dependence, a user can release \textit{exponentially} many samples in $\eps$, compared with only sublinearly many under the independence restriction, while maintaining the same accuracy. 
The achievability argument reveals an interesting connection to universal source coding. Let $\mu_{m,k}$ denote Shtarkov's normalized maximum-likelihood (NML) distribution \cite{shtarkov1987universal}, and let $C_{m,k}$ be its normalizing constant, known as the Shtarkov sum. We construct an $\eps$-LDP $m$-sampler by mixing the target distribution $P^{\otimes m}$ with $\mu_{m,k}$. The key property of NML is that $P^{\otimes m}\le C_{m,k}\mu_{m,k}$ for every $P\in\calP([k])$, with $C_{m,k}$ being the smallest possible constant satisfying such uniform domination over all input-independent reference distributions. A smaller domination constant permits the sampler to assign more probability to the target distribution without violating privacy. Crucially, for fixed $k$, the Shtarkov sum grows only polynomially with $m$, namely $C_{m,k}=\Theta(m^{(k-1)/2})$ \cite{rissanen1996fisher,grunwaldroos2020mdl}. This yields exponential sampling complexity, which we show is asymptotically optimal.

\paragraph{Exact minimax TV risk and optimal samplers for continuous distributions.}
For $\calP_{c_1,c_2,h}$, Theorem~\ref{thm:dependent-continuous-positive-exact} characterizes the exact minimax TV risk for every $c_1\ge0$, reducing the minimax problem to a one-dimensional optimization. The minimax-optimal $m$-sampler clips the rescaled joint likelihood ratio of $P^{\otimes m}$ relative to $H^{\otimes m}$ to a common interval $[b,e^\eps b]$, where $H$ is the distribution with density $h$ and $b$ is determined by the optimization. Moreover, Proposition~\ref{prop:dependent-f-projection} shows that the resulting sampling distribution is a projection of $P^{\otimes m}$ onto the set of distributions whose densities relative to $H^{\otimes m}$ lie in this interval, simultaneously for all $f$-divergences.

When $c_1=0$, Theorem~\ref{thm:dependent-continuous-zero-exact} provides a closed-form expression for the minimax risk for every $m$, $\eps$, and $f$-divergence, which is then used by  Corollary~\ref{cor:dependent-continuous-zero-capacity} to establish
\begin{equation}\label{eq:contribution20}
m_\eps^*(\alpha,\calP_{0,c_2,h})=\frac{\eps}{\log c_2}+O(1).
\end{equation}
Thus, dependence improves the sampling complexity by a \textit{logarithmic} factor in $\eps$ compared with optimal independent multi-sampling.
When $c_1>0$, the exact minimax TV risk does not generally admit a simple closed-form expression. Nevertheless, we derive tight upper and lower bounds in Proposition~\ref{prop:dependent-continuous-risk-bounds}, providing a sharp approximation on  the minimax risk. Building on this approximation, Theorem~\ref{thm:dependent-continuous-capacity} establishes second-order characterizations of the sampling complexity that, in particular, imply
\begin{equation}\label{eq:contribution21}
m_\eps^*(\alpha,\calP_{c_1,c_2,h})=\frac{\eps}{D_*}+O(\sqrt\eps),
\end{equation}
where $D_*\coloneqq\sup_{P\in\calP_{c_1,c_2,h}}D_{\kl}(P\|H)$ that admits the closed-form expression in \eqref{eq:dependent-continuous-Dstar}. Since $D_*<\eta_0$, dependence strictly improves the leading sampling-complexity coefficient compared with \eqref{eq:contribution02}.

\paragraph{The value of distributional information.}
Finally, we investigate the distinction between locally private multi-sampling and its baseline, namely user-level LDP. In the latter model, a mechanism receives $n$ independent samples from $P$ (rather than $P$ itself) and protects the entire input block under a single privacy budget. Although every user-level LDP mechanism induces an admissible private $m$-sampler, restricting access to $P$ through finitely many samples may increase the minimax risk. For $\calP([k])$, Theorem~\ref{thm:uldp-finite-input} shows that the difference between the two minimax TV risks is nonnegative and bounded above by $\binom{m}{2}/n$. Thus, locally private multi-sampling is the $n\to\infty$ limit of user-level LDP in minimax TV risk for fixed $m$, uniformly over the privacy budget.
We then demonstrate the downstream implications of this distinction on the UCI Adult dataset by comparing our independent and dependent $m$-samplers with a user-level LDP histogram estimation method. While independent multi-sampling often underperforms the user-level baseline, the dependent NML sampler achieves substantially lower excess Brier loss, excess classification risk, and histogram error in several settings with moderate release sizes, particularly at larger privacy budgets. These results highlight the practical value of exploiting dependence when direct access to the input distribution is available.

\subsection{Related Work}

\paragraph{Locally private sampling.}
Locally private sampling was originally introduced by Husain et al.\ \cite{husain2020local} and then subsequently studied by Park et al.\ \cite{park2024exactly} in the minimax framework for single-samplers. Their results identify single-samplers that are simultaneously minimax-optimal for all $f$-divergences. Our work takes this framework as its starting point and studies the release of an entire batch under one privacy budget. In particular, the optimal single-sampler is no longer sufficient to characterize the  multi-sampling problem, because the joint output distribution may exploit dependence that is unavailable to independent repetition.
Two related extensions of the single-sampling framework are \cite{zamanlooy2025locally,ghoukasian2025locally}. Zamanlooy et al.\  \cite{zamanlooy2025locally} study locally private sampling with auxiliary public distributions and derive minimax-optimal single-samplers in that setting. Ghoukasian et al.\ \cite{ghoukasian2025locally} study a local minimax criterion centered at a reference distribution, extending the global minimax perspective of \cite{park2024exactly}.

\paragraph{Differentially private sampling from datasets.}
A separate line of research studies private sampling under \textit{central} DP, where the sampler receives independent samples from an unknown distribution rather than the distribution itself. Raskhodnikova et al.\ \cite{NEURIPS2021_f2b5e92f} formalized differentially private single-sampling from datasets and showed that, for certain distribution classes, sampling requires fewer input samples than learning the underlying distribution. Subsequent work extended these results to Gaussian and product distribution families \cite{NEURIPS2023_f4eaa4b8,kamath_sampling,tasnim2025reveal}. Cheu and Nayak \cite{MultiSampling} introduced two variants for private multi-sampling and established sample-complexity bounds for finite distributions and Gaussian models. Both variants require the released samples to be independent and identically distributed. In \cite[Section~1.2]{MultiSampling}, they explicitly posed the question of whether allowing dependence among the released samples, while maintaining joint TV accuracy, could improve sample complexity. Recently, Moayedi et al.\ \cite{gaussianmultisampling} addressed this question for Gaussian distributions with unknown mean and covariance under approximate central DP. By establishing matching upper bounds for independent multi-sampling and lower bounds allowing arbitrary dependence, they showed that relaxing independence reduces sample complexity by at most logarithmic factors. In contrast, our results demonstrate that dependence can fundamentally alter the privacy--utility trade-off in locally private multi-sampling, yielding an exponential separation between independent and dependent samplers for finite alphabets.

\paragraph{User-level LDP and private distribution learning.}
Classical LDP typically considers users holding individual data records, with randomized response as a canonical example \cite{warner1965randomized,kasiviswanathan2011can}. User-level LDP extends this privacy guarantee to the entire dataset held by each user. A growing literature investigates the corresponding estimation and learning problems, particularly how the number of records per user affects the required number of users and the attainable statistical risk \cite{ghazi2021user,bassily2023user,learning_userpriv,acharya2023discrete,liu_discrete_dist_user,UserLDP_canonneLDP,UserLDP_Kent2026Rate,UserLDP_ma2024better,UserLDP_zhao2024learning}. Our formulation differs from these settings in that a private sampler receives the user's distribution $P$ directly, rather than a finite collection of samples drawn from $P$. In particular, any user-level $\eps$-LDP mechanism (see Section~\ref{sec:learning-applications} for definition) induces an admissible $\eps$-LDP $m$-sampler, by first drawing $X^m\sim P^{\otimes m}$ and then applying the mechanism. However, the converse does not hold in general. Hence, our formulation permits a larger class of private sampling procedures, and provides a flexible framework for users with heterogeneous local datasets, potentially differing in size or data modality. 
%A natural question is whether this flexibility can improve sampling accuracy. We answer this question affirmatively in Section~\ref{sec:learning-applications} both analytically and empirically.

\paragraph{Private synthetic data generation.}
Private synthetic data generation has been studied extensively through distribution estimation, private generative modeling, and differentially private data synthesis. Recent approaches include private synthesis using foundation-model inference APIs, as in the Private Evolution framework for images \cite{Lin2024DPSDA}, its extension to text \cite{Xie2024AugPE}, and more recent methods for tabular data \cite{Tran2026TabPE}. These works illustrate the importance of producing synthetic data that remains useful for downstream analysis under formal privacy guarantees.
The present work addresses a complementary information-theoretic problem. Rather than specifying a learning architecture or optimizing a task-specific notion of synthetic-data quality, we characterize fundamental limits on approximating an entire product distribution under a distribution-input LDP constraint. Our TV criterion is deliberately stronger than accuracy guarantees restricted to selected marginals, statistics, or downstream tasks. At the same time, our framework assumes access to the input distribution and should not be interpreted as directly replacing algorithms that must learn a model from private observations.

\paragraph{Sample amplification.}
Our work is also closely related to the sample amplification problem introduced by Axelrod et al.\ \cite{Axelrod2030SampleAmplification} and further developed in \cite{Axelrod2024SamleAmlification}. In classical sample amplification, the goal is to transform $n$ i.i.d.\ samples from an unknown distribution $P$ into $n+r$ samples whose joint distribution approximates $P^{\otimes(n+r)}$ in total variation. Although the target is a product distribution, the generated samples need not be independent. Indeed, \cite{Axelrod2024SamleAmlification} demonstrates that exploiting dependence can be crucial for sample amplification even in the absence of privacy constraints. The connection to our work lies in the role of dependence under different resource constraints. While sample amplification investigates whether dependence can increase the effective value of a limited number of input samples, our work investigates whether dependence can similarly increase the sampling utility of a fixed privacy budget. Our results demonstrate that, even when the input distribution is directly available, allowing dependence among the released samples can substantially improve their joint approximation to the target product distribution under LDP.

\paragraph{Universal coding and normalized maximum likelihood.}
Our discrete construction connects private sampling to the theory of universal source coding. Shtarkov's NML distribution \cite{shtarkov1987universal,rissanen1996fisher,grunwaldroos2020mdl} minimizes the worst-case pointwise log-loss regret over a statistical model class. Equivalently, it minimizes the constant required for a single probability distribution to dominate every member of the model class. In locally private multi-sampling, this same domination property controls the largest mixing weight that can be assigned to the target product distribution while preserving privacy.
The connection is useful because it translates a classical coding-theoretic quantity, the Shtarkov sum, into an achievable privacy budget. For finite alphabets, its polynomial growth is the basis of our exponentially growing sampling capacity. However, minimax optimality for coding regret does not imply exact minimax optimality under TV distance, as illustrated by a finite-parameter counterexample in Section~\ref{sec:dependent-discrete}. Our results therefore identify both the usefulness and the limits of NML as a tool for private sampling.

\subsection{Notation}
For a measurable space $\calX$, let $\calP(\calX)$ denote the set of probability distributions on $\calX$. For $k\in\bbN$, write $[k]\coloneqq\{1,\ldots,k\}$. For any two probability distribution $P, Q\in \calP(\calX)$, we write $P\leq C Q$ for some constant $C$ to denote $P(A)\leq C Q(A)$ for any measurable set $A\subseteq \calX$. We use $P^{\otimes m}$ to denote the distribution of $m$ independent samples from $P$.  
For a convex function $f:(0,\infty) \rightarrow \mathbb{R}$ satisfying $f(1)=0$ and two probability distributions $P\ll Q$ on $\calX$, we let $D_f(P\|Q)$ denote the $f$-divergence \cite{ali1966general, csiszar1967information} defined as 
\begin{equation}
    D_f(P\|Q) = \bbE_Q \Big[f\Big(\frac{dP}{dQ}\Big)\Big].
\end{equation}
Several well-known distance measures between distributions are examples of $f$-divergence with different convex functions. 
For instance, total variation distance $\tv(P,Q)$,  Kullback--Leibler (KL) divergence $D_{\kl}(P\|Q)$, and $\chi^2$-divergence $\chi^2(P\|Q)$ are $f$-divergences with $f(x)=|x-1|/2$, $f(x)=x\log x$, and $f(x) = x^2-1$, respectively. We write $\operatorname{Ber}(p)$ for the Bernoulli distribution with parameter $p$ and $\mathbf1_A$ for the indicator of a measurable set $A$. Finally, $(u)_+\coloneqq\max\{u,0\}$, and $\bbN$ denotes the positive integers.

\section{Problem Formulation}\label{sec:formulation}
Let $\calX$ be the data space, and let $\calP\subseteq\calP(\calX)$ be a prescribed class of input distributions. An $m$-sampler is a Markov kernel $\sM^{(m)}:\calP\to\calP(\calX^m)$ that maps an input distribution $P\in\calP$ to the joint distribution $\sM^{(m)}_P$ of $m$ released samples $(Y_1,\ldots,Y_m)$. Unless explicitly stated, we impose no independence assumption on the released samples.
\begin{definition}\label{def:ldp-msampler}
An $m$-sampler $\sM^{(m)}$ on $\calP$ is $\eps$-locally differentially private ($\eps$-LDP) if
$$\sM^{(m)}_P(A)\le e^\eps\sM^{(m)}_{P'}(A),$$
for every $P,P'\in\calP$ and every measurable $A\subseteq\calX^m$. We denote the class of all such samplers by $\calM_\eps^{(m)}(\calP)$. When $m=1$, we drop the superscript and write $\sM$, $\sM_P$, and $\calM_\eps(\calP)$, and refer to $\sM$ as a single-sampler.
\end{definition}
The privacy requirement in Definition~\ref{def:ldp-msampler} is imposed on the entire released batch $(Y_1,\ldots,Y_m)$. Thus, the user receives a single privacy budget $\eps$ for releasing all $m$ samples jointly. This is fundamentally different from applying an $\eps$-LDP 1-sampler  independently to generate each coordinate $Y_i$, which would in general incur an $m\eps$ privacy cost.

We measure the accuracy of a private $m$-sampler by the TV distance between its output distribution $\sM^{(m)}_P$ and the target distribution $P^{\otimes m}$. This leads to the minimax TV risk
\begin{equation}\label{eq:minimax}
\calR_m(\eps,\calP)\coloneqq\inf_{\sM^{(m)}\in\calM_\eps^{(m)}(\calP)}\sup_{P\in\calP}\tv(\sM_P^{(m)},P^{\otimes m}).
\end{equation}
By the data processing inequality, if $\calR_m(\eps,\calP)<\alpha$, then there exists an $\eps$-LDP $m$-sampler under which the distribution of any statistic computed from the released samples differs by at most $\alpha$ in TV from its distribution under $P^{\otimes m}$, uniformly over $P\in\calP$. This motivates two fundamental questions: how much privacy budget is needed to release $m$ samples at a prescribed accuracy $\alpha\in (0, 1)$, and how many samples can be released under a fixed privacy budget and at a prescribed accuracy $\alpha$? To address these two questions, we define the following two quantities. For a prescribed accuracy level $\alpha\in(0,1)$, we define the \textit{optimal privacy budget} as
$$\eps_m^*(\alpha,\calP)\coloneqq\inf\{\eps\ge0:\calR_m(\eps,\calP)\le\alpha\}.$$
Conversely, for a fixed privacy budget $\eps\ge0$, we define the \textit{sampling complexity} as
$$m_\eps^*(\alpha,\calP)\coloneqq\sup\{m\in\bbN:\calR_m(\eps,\calP)\le\alpha\}.$$
By convention, we define $m_\eps^*(\alpha,\calP)=0$ if the above set is empty. Thus, $\eps^*_{m}(\alpha, \calP)$ quantifies the privacy cost of releasing $m$ statistically faithful samples, whereas $m^*_{\eps}(\alpha, \calP)$ quantifies the largest number of samples that can be released under a fixed privacy budget. These two quantities provide complementary characterizations of the privacy--utility tradeoff in locally private multi-sampling.
When $m=1$, our formulation reduces to the minimax locally private sampling problem studied by \cite{park2024exactly}. Our objective is to characterize the privacy--utility tradeoff for $m>1$ and, in particular, quantify the gains from allowing dependence among the released samples.

\subsection{Independent multi-samplers}
\label{subsec:independent-baseline}

As a baseline, we consider $m$-samplers obtained by independently repeating a single-sampler. Thus, the baseline optimizes over all single-samplers.
\begin{definition}\label{def:independent-msampler}
An $m$-sampler is called \emph{independent} if it is obtained by independently applying the same single-sampler $\sM$ exactly $m$ times. We denote such an $m$-sampler by $\sM^{\otimes m}$, with output distribution $\sM_P^{\otimes m}$ at input $P$. The class of all $\eps$-LDP independent $m$-samplers over $\calP$ is denoted by $\calM_\eps^{\otimes m}(\calP)$.
\end{definition}
By basic composition, $\sM\in\calM_{\eps/m}(\calP)$ implies $\sM^{\otimes m}\in\calM_\eps^{(m)}(\calP)$. The converse follows by applying the privacy condition to events of the form $A^m$ for measurable $A\subseteq\calX$. Hence,
$$\calM_\eps^{\otimes m}(\calP)=\left\{\sM^{\otimes m}:\sM\in\calM_{\eps/m}(\calP)\right\}.$$
The corresponding minimax TV risk is
\begin{equation}\label{eq:minimaxInd}
\calR_m^{\mathsf{iid}}(\eps,\calP)\coloneqq\inf_{\sM^{\otimes m}\in\calM_\eps^{\otimes m}(\calP)}\sup_{P\in\calP}\tv(\sM_P^{\otimes m},P^{\otimes m}).
\end{equation}
Similarly, we define the optimal privacy budget and sampling complexity for independent $m$-samplers as
$$\eps_m^{*,\mathsf{iid}}(\alpha,\calP)\coloneqq\inf\{\eps\ge0:\calR_m^{\mathsf{iid}}(\eps,\calP)\le\alpha\}$$
and
$$m_\eps^{*,\mathsf{iid}}(\alpha,\calP)\coloneqq\sup\{m\in\bbN:\calR_m^{\mathsf{iid}}(\eps,\calP)\le\alpha\}.$$
Since $\calM_\eps^{\otimes m}(\calP)\subseteq\calM_\eps^{(m)}(\calP)$, we have $\calR_m(\eps,\calP)\le\calR_m^{\mathsf{iid}}(\eps,\calP)$ and, consequently, $\eps_m^*(\alpha,\calP)\le\eps_m^{*,\mathsf{iid}}(\alpha,\calP)$ and $m_\eps^*(\alpha,\calP)\ge m_\eps^{*,\mathsf{iid}}(\alpha,\calP)$. The gaps between these quantities quantify the benefits of allowing dependence among the released samples.

In Section~\ref{sec:independent}, we show that, independently repeating the minimax-optimal $(\eps/m)$-LDP single-samplers of \cite{park2024exactly} yields minimax-optimal independent $m$-samplers simultaneously for all $f$-divergences. These results provide a sharp benchmark for assessing the gains from dependent multi-sampling.

\subsection{Extension to general $f$-divergences}
\label{subsec:f-divergence}
More generally, we can measure sampling accuracy using an arbitrary $f$-divergence $D_f$. The corresponding minimax risks for general and independent $m$-samplers are defined, respectively, as
\begin{equation}\label{eq:minimax_f}
\calR_{m,f}(\eps,\calP)\coloneqq\inf_{\sM^{(m)}\in\calM_\eps^{(m)}(\calP)}\sup_{P\in\calP}D_f(P^{\otimes m}\|\sM_P^{(m)}),
\end{equation}
and
\begin{equation}\label{eq:minimaxInd_f}
\calR_{m,f}^{\mathsf{iid}}(\eps,\calP)\coloneqq\inf_{\sM^{\otimes m}\in\calM_\eps^{\otimes m}(\calP)}\sup_{P\in\calP}D_f(P^{\otimes m}\|\sM_P^{\otimes m}).
\end{equation}
Clearly, $\calR_{m,f}(\eps,\calP)\le\calR_{m,f}^{\mathsf{iid}}(\eps,\calP)$ for every $f$-divergence, with equality when $m=1$.
While our sampling complexity analysis focuses on TV distance, several of our minimax characterizations hold for arbitrary $f$-divergences. In these cases, we identify optimal samplers that attain the minimax risk \textit{simultaneously} for all $f$-divergences.

\section{Optimal Independent Multi-Sampling}
\label{sec:independent}
In this section, we characterize the exact minimax risks of independent $m$-samplers for arbitrary $f$-divergences for both classes $\calP([k])$ and $\calP_{c_1, c_2, h}$ and derive the corresponding optimal privacy budgets and sampling complexities. We first review the single-sampling results of \cite{park2024exactly}.

\subsection{Review of minimax-optimal single-samplers}
\label{subsec:single-review}

\paragraph{Finite alphabets.}
Let $\calX=[k]$, where $k\ge2$, and take $\calP=\calP([k])$. For every $\eta\ge0$, \cite[Theorem~3.1]{park2024exactly} characterizes the minimax risk for every $f$-divergence as
\begin{equation}\label{eq:Single_minimax_f}
\calR_{1,f}(\eta,\calP([k]))=a_\eta f(a_\eta^{-1})+(1-a_\eta)f(0),
\end{equation}
where
\begin{equation}\label{eq:a_k_eta}
a_\eta\coloneqq\frac{e^\eta}{e^\eta+k-1}.
\end{equation}
An $\eta$-LDP single-sampler attaining the minimax risk simultaneously for all $f$-divergences is given by
\begin{equation}\label{eq:SingleMechanism}
\sM_{\eta,P}(x)=\max\Big\{\frac{P(x)}{r_P},\frac{1}{e^\eta+k-1}\Big\},
\end{equation}
where $r_P>0$ normalizes the right-hand side and can be chosen in $\in[1,a_\eta^{-1}]$. In particular, this single-sampler satisfies
\begin{equation}\label{eq:single-domination}
\sM_{\eta,P}(x)\ge a_\eta P(x)
\end{equation}
for every $P\in\calP([k])$ and $x\in[k]$.

\paragraph{Continuous alphabets.}
For continuous distributions, \cite[Theorem~3.3]{park2024exactly} establishes an exact minimax characterization for classes of distributions with densities bounded relative to a common reference density $h$. Let $H$ denote the probability distribution on $\bbR^d$ with density $h$, and consider
\begin{equation}\label{eq:envelope-family}
\calP_{c_1,c_2,h}\coloneqq\left\{P\in\calP(\bbR^d):c_1h(x)\le p(x)\le c_2h(x)\text{ for a.e. }x\right\},
\end{equation}
where $p$ denotes the density of $P$ with respect to Lebesgue measure and $0\le c_1<1<c_2<\infty$. When $c_2\le e^\eta c_1$, the identity single-sampler $\sM_{\eta,P}=P$ is $\eta$-LDP, and hence the minimax risk is zero. For $c_2>e^\eta c_1$, the minimax risk for every $f$-divergence is given by
\begin{equation}\label{eq:continuous-single-risk}
\calR_{1,f}(\eta,\calP_{c_1,c_2,h})=\frac{r_2-1}{r_2-r_1}f(r_1)+\frac{1-r_1}{r_2-r_1}f(r_2),
\end{equation}
where
\begin{equation}\label{eq:continuous-parameters}
b_\eta\coloneqq\frac{1}{1+(e^\eta-1)\tau},\qquad r_1\coloneqq\frac{c_1}{b_\eta},\qquad r_2\coloneqq\frac{c_2}{b_\eta e^\eta},\qquad \tau\coloneqq\frac{1-c_1}{c_2-c_1}.
\end{equation}
An $\eta$-LDP single-sampler $\sM_\eta$ attaining the minimax risk simultaneously for all $f$-divergences has output density
\begin{equation}\label{eq:continuous-clipping}
q_{\eta,P}(x)=\operatorname{clip}\left(\frac{p(x)}{r_P};\,b_\eta h(x),\,b_\eta e^\eta h(x)\right),
\end{equation}
where $\operatorname{clip}(u;\ell,v)\coloneqq\min\{v,\max\{\ell,u\}\}$ and $r_P\in(r_1,r_2]$ normalizes the right-hand side. In particular, this single-sampler satisfies $dP/d\sM_{\eta,P}\in [r_2, r_2]$ almost surely, for every $P\in\calP_{c_1,c_2,h}$.

\begin{remark}
Park et al.\ \cite[Appendix~C.2.1]{park2024exactly} also propose alternative minimax-optimal single-samplers based on mixing the input distribution with a common reference distribution. Specifically, the single-samplers
\begin{equation}\label{eq:LinearSingleDiscrete}
P\mapsto \Big(\frac{e^\eta-1}{e^\eta+k-1}\Big)P+\Big(\frac{k}{e^\eta+k-1}\Big)U,
\end{equation}
and
\begin{equation}\label{eq:LinearSingleContinuous}
P\mapsto \frac{b_\eta(e^\eta-1)}{c_2-c_1}P+\frac{b_\eta(c_2-c_1e^\eta)}{c_2-c_1}H,
\end{equation}
are $\eta$-LDP and attain the minimax risk simultaneously for all $f$-divergences over $\calP([k])$ and $\calP_{c_1,c_2,h}$, respectively, where $U$ denotes the uniform distribution on $[k]$ and the latter construction assumes $c_2>e^\eta c_1$. These single-samplers are easier to implement than their clipping counterparts in \eqref{eq:SingleMechanism} and \eqref{eq:continuous-clipping}, as they avoid computing the input-dependent normalizing constant $r_P$. Nevertheless, the clipping single-samplers provide better \textit{pointwise} approximations, incurring no larger $f$-divergence error for every input distribution. We will use both constructions to develop private $m$-samplers.
\end{remark}

\subsection{Exact minimax risk of independent $m$-samplers}
\label{subsec:independent-risk}
Recall that optimizing over $\eps$-LDP independent $m$-samplers (Definition~\ref{def:independent-msampler}) amounts to optimizing over $\eta$-LDP single-samplers with $\eta=\eps/m$. However, the minimax optimality of a single-sampler does not directly imply that of its independent repetition.

For a single-sampler $\sM_\eta:P\mapsto \sM_{\eta,P}$ satisfying $P\ll\sM_{\eta,P}$, let $L_P=dP/d\sM_{\eta,P}$. Independence gives
$$D_f(P^{\otimes m}\|\sM_{\eta,P}^{\otimes m})=\bbE\left[f\left(\prod_{i=1}^mL_i\right)\right],$$
where $L_1,\ldots,L_m$ are independent copies of $L_P$ under $\sM_{\eta,P}$. We exploit this product structure and the likelihood-ratio bounds of the optimal single-samplers to characterize the exact minimax risk of independent $m$-samplers for both finite and continuous cases.

\paragraph{Finite alphabets.}
We begin by giving the exact minimax risk of independent $m$-samplers on $\calP([k])$. 
\begin{theorem}\label{thm:independent-f}
For every $k\ge2$, $m\ge1$, $\eps\ge0$, and $f$-divergence $D_f$, we have 
\begin{equation}\label{eq:independent-f-exact}
\mathcal R^{\mathsf{iid}}_{m,f}(\eps, \calP([k]))= t_{m,\eps}f(t_{m,\eps}^{-1})+(1-t_{m,\eps})f(0),
\end{equation}
where $t_{m,\eps} \coloneqq a^m_{\eps/m}$, that is, 
\begin{equation}\label{eq:t_m_k_epsilon}
    t_{m,\eps}\coloneqq\Big[\frac{e^{\eps/m}}{e^{\eps/m}+k-1}\Big]^m.
\end{equation}
Moreover, $\sM_{\eps/m}^{\otimes m}$, with $\sM_{\eta}$ given in \eqref{eq:SingleMechanism}, is minimax-optimal simultaneously for all $f$-divergences.
\end{theorem}
\begin{proof}
Set $\eta=\eps/m$ and $a=a_\eta$. Since the single-sampler $\sM_\eta$ in \eqref{eq:SingleMechanism} is $\eta$-LDP, its independent repetition $\sM_\eta^{\otimes m}$ is $\eps$-LDP. Tensorizing \eqref{eq:single-domination} yields
$$\sM_{\eta,P}^{\otimes m}(x^m)\ge a^mP^{\otimes m}(x^m),$$
for every $x^m\in[k]^m$. Hence, $P^{\otimes m}\ll\sM_{\eta,P}^{\otimes m}$ and the corresponding likelihood ratio lies in $[0,a^{-m}]$. Applying Lemma~\ref{lem:densityRatioBddToDivBdd} gives
$$D_f(P^{\otimes m}\|\sM_{\eta,P}^{\otimes m})\le a^mf(a^{-m})+(1-a^m)f(0),$$
which establishes the desired upper bound.

For the converse, fix any $\sM\in\calM_\eta(\calP([k]))$.
Since $\sM$ is $\eta$-LDP, it must satisfy $\sM_P(x)\leq e^\eta \sM_{P'}(x)$ for any arbitrary pair of distributions $P, P'\in \calP([k])$. Applying this constraint only to point mass distributions $\delta_i$ and $\delta_j$ for some $i, j\in [k]$ and setting $q_i(j)\coloneqq \sM_{\delta_i}(j)$ for $i,j\in[k]$, we obtain $q_i(j)\ge e^{-\eta}q_j(j)$ whenever $i\ne j$. Consequently,
$$k=\sum_{i,j=1}^kq_i(j)\ge(1+(k-1)e^{-\eta})\sum_{j=1}^kq_j(j),$$
implying $\sum_{j=1}^k q_j(j)\leq k a$. Therefore, $q_j(j)\le a$ for some $j\in[k]$. Choosing $P=\delta_j$, we obtain
\begin{align*}
\sup_{P\in\calP([k])}D_f(P^{\otimes m}\|\sM_P^{\otimes m})
&\ge D_f(\Ber(1)\|\Ber(q_j(j)^m))\\
&\ge D_f(\Ber(1)\|\Ber(a^m))\\
&=a^mf(a^{-m})+(1-a^m)f(0),
\end{align*}
where the second inequality follows from the fact that $D_f(\Ber(1)\|\Ber(s))$ is nonincreasing in $s\in[0,1]$.\footnote{For $0\le s\le t\le1$ with $s<1$, the binary channel that maps $0$ to $1$ with probability $(t-s)/(1-s)$ and leaves $1$ unchanged maps $\Ber(s)$ to $\Ber(t)$ while preserving $\Ber(1)$. The monotonicity follows from the data processing inequality.} Since $\sM$ was arbitrary, this establishes the desired lower bound. 
\end{proof}
For total variation, Theorem~\ref{thm:independent-f} specializes to
\begin{equation}\label{eq:independent-tv-exact}
\mathcal R^{\mathsf{iid}}_{m}(\eps, \calP([k]))=1-\Big[\frac{e^{\eps/m}}{e^{\eps/m}+k-1}\Big]^m.
\end{equation}
The same theorem gives exact independent minimax risks for other $f$-divergences. For instance, for KL divergence and $\chi^2$-divergence, it implies $\mathcal R^{\mathsf{iid}}_{m,\kl}(\eps, \calP([k]))=-\log t_{m,\eps}$ and $\mathcal R^{\mathsf{iid}}_{m,\chi^2}(\eps, \calP([k]))=t_{m,\eps}^{-1}-1$, respectively. Note that, similar to the single-sampling case, if $f(0)=+\infty$, the minimax risk in \eqref{eq:independent-f-exact} is infinite for every finite $\eps$.

\paragraph{Continuous alphabets.}
The continuous single-sampling result also yields an exact multi-sampling theorem, although a separate converse is needed. 
For $c_2>e^\eta c_1$, define
\begin{equation}\label{eq:u_eta}
u_\eta\coloneqq\frac{1-r_1}{r_2-r_1}=\tau b_\eta e^\eta,
\end{equation}
where $r_1, r_2, \tau$, and $b_\eta$ are defined in \eqref{eq:continuous-parameters}.
\begin{theorem}\label{thm:independent-continuous-f}
Let $\calP=\calP_{c_1,c_2,h}$ with $0\le c_1<1<c_2<\infty$. If $c_2>e^\eta c_1$, then, for every $f$-divergence,
\begin{equation}\label{eq:independent-continuous-f}
\calR^{\mathsf{iid}}_{m,f}(\eps,\calP_{c_1,c_2,h})=\sum_{j=0}^m\binom mj u_\eta^j(1-u_\eta)^{m-j}f\big(r_2^j r_1^{m-j}\big),
\end{equation}
where $u_\eta$ was defined in \eqref{eq:u_eta} and $\eta=\eps/m$. The infimum is attained simultaneously for every $f$-divergence by $\sM_{\eta}^{\otimes m}$, where $\sM_\eta$ is the clipped single-sampler in \eqref{eq:continuous-clipping}. If $c_1>0$ and $e^\eta\ge c_2/c_1$, then the minimax risk is zero, attained by the identity single-sampler applied independently.
\end{theorem}
\begin{proof}
If $c_1>0$ and $c_2\le e^\eta c_1$, then the identity single-sampler is $\eta$-LDP, and its independent repetition has zero risk. We therefore assume $c_2>e^\eta c_1$.

\textit{Achievability.} 
Let $Q_P=\sM_{\eta, P}$ denote the output distribution of the clipped single-sampler with its density $q_{\eta,P}$ given in \eqref{eq:continuous-clipping}. It can be verified that $P\ll Q_P$. Moreover, the clipping construction guarantees that the likelihood ratio $L=dP/dQ_P$ satisfies $r_1\le L\le r_2$, $Q_P$-almost surely, and $\mathbb E_{Q_P}[L]=1$. For any convex function $g$ on $[0,\infty)$, define $\widetilde g(t)=g(t)-g(1)$, which is a valid $f$-divergence generator. Applying Lemma~\ref{lem:densityRatioBddToDivBdd} to $P$ and $Q_P$, we obtain 
\begin{align*}
\mathbb E_{Q_P}[g(L)]-g(1)
&=D_{\widetilde g}(P\|Q_P)\\
&\le (1-u_\eta)\big[g(r_1)-g(1)\big]
+u_\eta\big[g(r_2)-g(1)\big],
\end{align*}
and thus 
\begin{equation}\label{eq:Proof_Achievablity0}
\mathbb E_{Q_P}[g(L)]
\le (1-u_\eta)g(r_1)+u_\eta g(r_2).
\end{equation}
In other words, $L$ is dominated in convex order by a two-point random variable supported on $\{r_1,r_2\}$ with probabilities $1-u_\eta$ and $u_\eta$.

Let $L_1,\ldots,L_m$ be independent copies of $L$, and let $Z_1,\ldots,Z_m$ be independent copies of this two-point random variable. Since $z\mapsto f(az)$ is convex for every $a\ge0$, conditioning on all but one coordinate and applying \eqref{eq:Proof_Achievablity0} successively yields
\begin{align*}
D_f(P^{\otimes m}\|Q_P^{\otimes m})&=\mathbb E\Big[f\Big(\prod_{i=1}^mL_i\Big)\Big]\\
& \le\mathbb E\Big[f\Big(\prod_{i=1}^mZ_i\Big)\Big]\\
&= \sum_{j=0}^m\binom mj u_\eta^j(1-u_\eta)^{m-j}f(r_2^j r_1^{m-j}),
\end{align*}
establishing the upper bound of \eqref{eq:independent-continuous-f}.

\textit{Converse.}
Fix an arbitrary $\eta$-LDP single-sampler $\sM$ on $\calP_{c_1,c_2,h}$. For any measurable set $A$ with $H(A)=\tau$, consider the input distribution $P_A$ with density
$$p_A(x)=c_2h(x)\mathbf1_A(x)+c_1h(x)\mathbf1_{A^c}(x).$$
By the definition of $\tau$, we have $P_A\in\calP_{c_1,c_2,h}$ and $P_A(A)=w\coloneqq c_2\tau$. Each such $P_A$ assigns probability $w$ to its high-density region $A$. The key observation is that privacy prevents a sampler from assigning arbitrarily high probability to this region uniformly over all admissible choices of $A$.

For every sufficiently large integer $T$, Lemma~\ref{lem:bounded-overlap} provides measurable sets $A_1,\ldots,A_T$, each of $H$-measure $\tau$, such that every point belongs to at most $\lceil T\tau\rceil$ of these sets. Let $P_i=P_{A_i}$ and $Q_i=\sM_{P_i}$. 
Thus, Lemma~\ref{Lem:Private-incidence-bound} implies that 
\begin{equation}\label{eq:continuous-packing-bound}
\min_{i\in[T]}Q_i(A_i)\le v_T\coloneqq\frac{\lceil T\tau\rceil e^\eta}{\lceil T\tau\rceil e^\eta+T-\lceil T\tau\rceil }.
\end{equation}
For each sufficiently large $T$, choose such an index and denote the corresponding set, input distribution, and output distribution by $A_T$, $P_T$, and $Q_T$, respectively. Then $P_T(A_T)=w$ and $z_T\coloneqq Q_T(A_T)\le v_T$.

Because $\lceil T\tau\rceil /T\to\tau$, we have $v_T\to\tau e^\eta/(1-\tau+\tau e^\eta)=u_\eta$. Furthermore, $c_2>e^\eta c_1$ implies $u_\eta<w$, so $v_T<w$ for all sufficiently large $T$.
Applying the binary quantization $x\mapsto\mathbf1_{A_T}(x)$ independently to each coordinate and using data processing, we obtain
$$D_f(P_T^{\otimes m}\|Q_T^{\otimes m})\ge D_f(\operatorname{Ber}(w)^{\otimes m}\|\operatorname{Ber}(z_T)^{\otimes m}).$$
The right-hand side is nonincreasing in $z_T\in[0,w]$.\footnote{To see this, for any $0\le z\le v\le w$, consider the binary channel that retains its input with probability $(w-v)/(w-z)$ and otherwise replaces it with an independent $\operatorname{Ber}(w)$ draw. This channel leaves $\operatorname{Ber}(w)$ invariant and maps $\operatorname{Ber}(z)$ to $\operatorname{Ber}(v)$. The claimed monotonicity therefore follows by applying this channel independently to the $m$ coordinates and invoking data processing.}
Since $z_T\le v_T<w$, it follows that
\begin{align*}
    \sup_{P\in\calP_{c_1,c_2,h}}D_f(P^{\otimes m}\|\sM_P^{\otimes m})&\ge D_f(P_T^{\otimes m}\|Q_T^{\otimes m}) \\
    &\geq D_f(\operatorname{Ber}(w)^{\otimes m}\|\operatorname{Ber}(z_T)^{\otimes m})\\
    &\geq D_f(\operatorname{Ber}(w)^{\otimes m}\|\operatorname{Ber}(v_T)^{\otimes m}).
\end{align*}
Letting $T\to\infty$ and using lower semicontinuity of $f$-divergences (see e.g., \cite[Proposition 2.2]{minimization_fDivergence}) on the finite binary product alphabet gives
\begin{align*}
    \sup_{P\in\calP_{c_1,c_2,h}}D_f(P^{\otimes m}\|\sM_P^{\otimes m})&\ge D_f(\operatorname{Ber}(w)^{\otimes m}\|\operatorname{Ber}(u_\eta)^{\otimes m}) \\ 
&=\sum_{j=0}^m
\binom mj
u_\eta^j(1-u_\eta)^{m-j}
f(r_2^j r_1^{m-j}),
\end{align*}
where the equality follows from the facts that $w/u_\eta=r_2$ and $(1-w)/(1-u_\eta)=r_1$. Since $\sM$ was arbitrary, the desired minimax lower bound follows, completing the proof.
\end{proof}
For total variation, Theorem~\ref{thm:independent-continuous-f} yields the following explicit finite sum for the nontrivial case $c_2>e^\eta c_1$
\begin{equation}\label{eq:independent-continuous-tv}
\calR_m^{\mathsf{iid}}(\eps,\calP_{c_1,c_2,h})=\frac12\sum_{j=0}^m\binom mj u_\eta^j(1-u_\eta)^{m-j}\left|r_2^j r_1^{m-j}-1\right|,
\end{equation}
with $\eta=\frac\eps m$. Moreover,  when $c_1=0$, we have $r_1=0$ and $r_2=u_\eta^{-1}=1+(c_2-1)e^{-\eta}$. Consequently, \eqref{eq:independent-continuous-f} reduces to
\begin{equation}\label{eq:independent-continuous-zero-f}
\calR_{m,f}^{\mathsf{iid}}(\eps,\calP_{0,c_2,h})=u_\eta^mf(u_\eta^{-m})+(1-u_\eta^m)f(0),
\end{equation}
which coincides with the discrete minimax risk in \eqref{eq:independent-f-exact} after replacing $k$ by $c_2$.

\subsection{Privacy budget and sampling complexity}
\label{subsec:independent-capacity}
We now derive the optimal privacy budget $\eps_m^{*,\mathsf{iid}}$ and sampling complexity $m_\eps^{*,\mathsf{iid}}$ for both discrete and continuous data distributions from the exact minimax TV risks established above.

\begin{corollary}\label{cor:independent-capacity}
For every $k\ge2$, $m\ge1$, and $\alpha\in (0,1)$, the minimum privacy budget is
\begin{equation}\label{eq:independent-eps-exact}
\eps_m^{*,\mathsf{iid}}(\alpha,\calP([k]))=m\Big(\log\frac{k-1}{e^{c_\alpha/m}-1}\Big)_+,
\end{equation}
where $c_\alpha\coloneqq-\log(1-\alpha)$. In particular, as $m\to\infty$,
\begin{equation}\label{eq:independent-eps-asymptotic}
\eps_m^{*,\mathsf{iid}}(\alpha,\calP([k]))=m\log m+m\log\frac{k-1}{c_\alpha}-\frac{c_\alpha}{2}+O_{k,\alpha}(m^{-1}).
\end{equation}
Conversely, as $\eps\to\infty$, the sampling complexity satisfies
\begin{equation}\label{eq:independent-capacity-asymptotic}
m_\eps^{*,\mathsf{iid}}(\alpha,\calP([k]))=\frac{\eps}{W\!\left(\frac{k-1}{c_\alpha}\eps\right)}+O_{k,\alpha}(1),
\end{equation}
where $W$ denotes the principal branch of the Lambert $W$ function. Consequently, $m_\eps^{*,\mathsf{iid}}(\alpha,\calP([k]))=(1+o(1))\eps/\log\eps$.
\end{corollary}
The proof of this corollary is given in Appendix~\ref{app:ProofCor_independent-capacity}. For continuous distribution $\calP_{c_1, c_2, h}$ with $c_1=0$, an equally explicit characterization for the sampling complexity can be obtained. As stated earlier, the minimax risk $\calR_m^{\mathsf{iid}}(\eps,\calP_{0, c_2, h})$ in Theorem~\ref{thm:independent-continuous-f} coincides precisely with $\calR_m^{\mathsf{iid}}(\eps,\calP([k]))$ in Theorem~\ref{thm:independent-f} after replacing $k$ by $c_2$. Thus, despite the continuous output space, the privacy budget and sampling complexity exhibit exactly the same scaling as in the discrete setting.
\begin{corollary}\label{cor:independent-continuous-zero-capacity}
Let $\calP=\calP_{0,c_2,h}$ with $c_2>1$. For every $m\ge1$ and $\alpha\in (0, 1)$, we have 
\begin{equation}\label{eq:continuous-zero-eps}
\eps_m^{*,\mathsf{iid}}(\alpha,\calP_{0,c_2,h})=m\left(\log\frac{c_2-1}{e^{c_\alpha/m}-1}\right)_+.
\end{equation}
Moreover, as $\eps\to\infty$,
\begin{equation}\label{eq:continuous-zero-capacity-asymptotic}
m_\eps^{*,\mathsf{iid}}(\alpha,\calP_{0,c_2,h})=\frac{\eps}{W\!\left(\frac{c_2-1}{c_\alpha}\eps\right)}+O_{c_2,\alpha}(1).
\end{equation}
In particular, $m_\eps^{*,\mathsf{iid}}(\alpha,\calP([k]))=(1+o(1))\eps/\log\eps$.
\end{corollary}
When $c_1>0$, the behavior of the optimal privacy budget and sampling complexity is fundamentally different. Unlike the case $c_1=0$, where the minimax risk is strictly positive for every finite $\eps$, here $\calR_m^{\mathsf{iid}}(\eps,\calP_{c_1,c_2,h})=0$ whenever $\eps\ge m\log(c_2/c_1)$, as achieved by independently repeating the identity single-sampler. Consequently, $\eps_m^{*,\mathsf{iid}}(\alpha,\calP_{c_1,c_2,h})\le m\log(c_2/c_1)$. The following proposition refines this bound and establishes second-order asymptotics for both the optimal privacy budget and sampling complexity.
\begin{proposition}\label{prop:continuous-positive-capacity}
Fix $0<c_1<1<c_2<\infty$ and $\alpha\in(0,1)$. As $m\to\infty$, we have
\begin{equation}\label{eq:continuous-positive-eps-asymptotic}
\eps_m^{*,\mathsf{iid}}(\alpha,\calP_{c_1,c_2,h})=m\eta_0-\beta_\alpha\sqrt m+o(\sqrt m),
\end{equation}
where $\eta_0\coloneqq\log(c_2/c_1)$ and
$$\beta_\alpha\coloneqq\frac{2(c_2-c_1)\Phi^{-1}((1+\alpha)/2)}{\sqrt{c_1c_2(1-c_1)(c_2-1)}},$$
with $\Phi$ denoting the standard normal distribution function. Conversely, as $\eps\to\infty$,
\begin{equation}\label{eq:continuous-positive-capacity-asymptotic}
m_\eps^{*,\mathsf{iid}}(\alpha,\calP_{c_1,c_2,h})=\frac{\eps}{\eta_0}+\frac{\beta_\alpha}{\eta_0^{3/2}}\sqrt\eps+o(\sqrt\eps).
\end{equation}
\end{proposition}
The proof of this proposition is given in Appendix~\ref{app:ProofProp_continuous-positive-capacity}. In summary, at fixed TV accuracy, optimal independent multi-sampling requires a privacy budget of order $m\log m$ for $\calP([k])$ and $\calP_{0,c_2,h}$, and of order $m$ for $\calP_{c_1,c_2,h}$ with $c_1>0$. In the next section, we show how allowing dependence among the released samples substantially reduces these privacy costs.

\section{Dependent Multi-Sampling: Discrete Distributions}
\label{sec:dependent-discrete}
We now study private $m$-samplers whose outputs are not required to be independent, focusing first on the class $\calP([k])$ of discrete distributions. As in the previous section, our goal is to approximate the product distribution $P^{\otimes m}$ under a single $\eps$-LDP constraint on the entire output vector. Recall that, for fixed $k\ge2$ and fixed TV accuracy, optimal independent sampling over $\calP([k])$ requires a privacy budget of order $m\log m$. We show that allowing dependence among the released samples reduces this to order $\log m$, resulting in a substantial reduction in the required privacy budget.

A simple way to construct a dependent sampler is to mix the target distribution $P^{\otimes m}$ with an input-independent reference distribution. More precisely, suppose that there exists a probability distribution $Q_0$ on $\calX^m$ and a constant $C\ge1$ such that
\begin{equation}\label{eq:domination}
    P^{\otimes m}\le CQ_0
\end{equation}
for every $P\in\calP$, where the inequality means that $P^{\otimes m}(A)\le CQ_0(A)$ for every measurable set $A\subseteq\calX^m$. Consider the following $m$-sampler, which we call the \textit{common-reference sampler}:
\begin{equation}\label{eq:dependent-common-reference}
\sM^{(m)}_P=\lambda P^{\otimes m}+(1-\lambda)Q_0,\qquad \lambda\coloneqq\frac{e^\eps-1}{e^\eps+C-1}.
\end{equation}
This sampler is $\eps$-LDP. Indeed, the domination condition \eqref{eq:domination} implies that, for every $P\in\calP$,
$$(1-\lambda)Q_0\le\sM^{(m)}_P\le e^\eps(1-\lambda)Q_0.$$
Consequently, $\sM^{(m)}_P\le e^\eps\sM^{(m)}_{P'}$ for all $P,P'\in\calP$. Moreover, its approximation error satisfies
\begin{equation}\label{eq:dependent-common-reference-tv}
\tv(P^{\otimes m},\sM^{(m)}_P)=(1-\lambda)\tv(P^{\otimes m},Q_0).
\end{equation}
The sampler in \eqref{eq:dependent-common-reference} has a simple interpretation: with probability $\lambda$, it releases $m$ independent samples drawn exactly from $P$; otherwise, it generates the entire output vector from the reference distribution $Q_0$. It is worth noting even if $Q_0$ is a product distribution, its mixture with $P^{\otimes m}$ generally induces dependence among the released samples. 

This construction applies to both classes of distributions $\calP([k])$, studied in this section, $\calP_{c_1,c_2,h}$, studied in the next section. For $\calP([k])$, a natural choice for the reference distribution is $Q_0=U_m$, the uniform distribution on $[k]^m$. Since $P^{\otimes m}(y^m)\le1=k^mU_m(y^m)$ for every $y^m\in[k]^m$, we obtain the $\eps$-LDP common-reference sampler
\begin{equation}\label{eq:dependent-uniform-sampler}
\sM^{(m)}_P=\frac{e^\eps-1}{e^\eps+k^m-1}P^{\otimes m}+\frac{k^m}{e^\eps+k^m-1}U_m,
\end{equation}
which is a natural generalization of the optimal single-sampler \eqref{eq:LinearSingleDiscrete}. 
The effectiveness of this general construction, however, depends critically on the choice of reference distribution $Q_0$. The uniform distribution $U_m$ leads to the domination constant $k^m$, which grows \textit{exponentially} with $m$. We propose an alternative choice for $Q_0$ based on Shtarkov's normalized maximum-likelihood (NML) distribution and show that it substantially reduces the domination constant to a quantity that grows only \textit{polynomially} with $m$ for fixed $k$. 

\subsection{Normalized maximum-likelihood sampler}
\label{subsec:NML}
Although the uniform mixture \eqref{eq:dependent-uniform-sampler} already provides a valid dependent sampler, its privacy guarantee relies on the potentially loose domination bound $P^{\otimes m}\le k^mU_m$. A more effective construction can be obtained by choosing a reference distribution that minimizes the required domination constant.
This leads naturally to Shtarkov's normalized maximum-likelihood (NML) distribution, introduced in universal source coding to minimize worst-case pointwise log-loss regret \cite{shtarkov1987universal,rissanen1996fisher,grunwaldroos2020mdl,Wu2026Online}. In the present setting, NML provides a probability distribution $\mu_{m,k}$ on $[k]^m$ and the \textit{smallest} possible constant $C_{m,k}$ such that
$$P^{\otimes m}\le C_{m,k}\mu_{m,k},\qquad P\in\calP([k]).$$
As we will see, replacing $U_m$ with $\mu_{m,k}$ in \eqref{eq:dependent-common-reference} substantially improves the achievable minimax risk.

For $y^m=(y_1,\ldots,y_m)\in[k]^m$, let $n_i(y^m)$ denote the number of occurrences of symbol $i$. Define the maximum likelihood
$$g_{m,k}(y^m)\coloneqq\max_{P\in\calP([k])}P^{\otimes m}(y^m).$$
It can be verified that this maximum is attained by the empirical distribution $\hat P=(\hat P_1, \ldots, \hat P_k)$ with $\hat P_i=n_i(y^m)/m$ and consequently,  
\begin{equation}\label{eq:dependent-discrete-envelope}
g_{m,k}(y^m)=\prod_{i=1}^k\left(\frac{n_i(y^m)}m\right)^{n_i(y^m)},
\end{equation}
with the convention that $0^0=1$. The normalizing constant
\begin{equation}\label{eq:Shtarkov_sum}
    C_{m,k}\coloneqq\sum_{y^m\in[k]^m}g_{m,k}(y^m)
\end{equation}
is called the \textit{Shtarkov sum}. Since there are $m!/(n_1!\cdots n_k!)$ sequences with occurrence counts $(n_1,\ldots,n_k)$, grouping the terms according to these counts gives
\begin{equation}\label{eq:dependent-shtarkov-sum}
C_{m,k}=\sum_{\substack{n_1+\cdots+n_k=m\\n_i\ge0}}\frac{m!}{n_1!\cdots n_k!}\prod_{i=1}^k\left(\frac{n_i}{m}\right)^{n_i}.
\end{equation}
The NML distribution $\mu_{m,k}\in \calP([k]^m)$ is then defined \cite{shtarkov1987universal,rissanen1996fisher} by
\begin{equation}\label{eq:dependent-nml-distribution}
\mu_{m,k}(y^m)\coloneqq\frac{g_{m,k}(y^m)}{C_{m,k}},\qquad y^m\in[k]^m.
\end{equation}
By construction, $P^{\otimes m}(y^m)\le C_{m,k}\mu_{m,k}(y^m)$ for every $P$ and $y^m$. Moreover, $C_{m,k}$ is the smallest possible domination constant among all input-independent reference distributions. To see this, suppose that some distribution $Q$ on $[k]^m$ satisfies $P^{\otimes m}\le CQ$ for all $P\in\calP([k])$. Taking the supremum over $P$ at each $y^m$ gives $g_{m,k}(y^m)\le CQ(y^m)$, and summing over $[k]^m$ yields $C_{m,k}\le C$. 
Equivalently, Shtarkov sum solves the minimax pointwise log-loss regret problem
\begin{equation}\label{eq:NMLminimax_optiamlity}
    \inf_Q\sup_{P\in\calP([k])}\sup_{y^m\in[k]^m}\log\frac{P^{\otimes m}(y^m)}{Q(y^m)}=\log C_{m,k},
\end{equation}
where the infimum is over probability distributions $Q$ on $[k]^m$. For private sampling, this optimal domination property allows us to assign more probability to the target distribution $P^{\otimes m}$ while maintaining the same LDP guarantee.

We now apply the common-reference construction \eqref{eq:dependent-common-reference} using $\mu_{m,k}$ in place of $Q_0$.

\begin{definition}[The NML $m$-sampler]\label{def:NML_sampler}
For every $k\ge2$, $m\ge1$, and $\eps\ge0$, the NML $m$-sampler is defined as
\begin{equation}\label{eq:NML_Mechanism}
\sM^{(m),\mathrm{NML}}_P\coloneqq\lambda_{m,\eps}P^{\otimes m}+(1-\lambda_{m,\eps})\mu_{m,k},\qquad \lambda_{m,\eps}\coloneqq\frac{e^\eps-1}{e^\eps+C_{m,k}-1}.
\end{equation}
\end{definition}
The NML sampler has the same mixture structure as \eqref{eq:dependent-uniform-sampler}, but replaces the uniform reference measure with a distribution adapted to the entire class $\{P^{\otimes m}:P\in\calP([k])\}$. In particular, sequences with smaller maximum likelihood receive less reference probability, without compromising the domination guarantee. The following proposition formalizes its privacy and accuracy properties.

\begin{proposition}\label{prop:nml-private-sampling}
The NML $m$-sampler given in Definition~\ref{def:NML_sampler} is $\eps$-LDP. 
Moreover, we have 
\begin{equation}\label{eq:dependent-discrete-nml-tv}
\sup_{P\in\calP([k])}\tv(P^{\otimes m},\sM^{(m),\mathrm{NML}}_P)=\frac{C_{m,k}-1}{e^\eps+C_{m,k}-1}.
\end{equation}
More generally, for every $f$-divergence $D_f$,
\begin{equation}\label{eq:dependent-discrete-nml-f}
\sup_{P\in\calP([k])}D_f(P^{\otimes m}\|\sM^{(m),\mathrm{NML}}_P)=a_{m,\eps}f(a_{m,\eps}^{-1})+(1-a_{m,\eps})f(0),
\end{equation}
where $a_{m,\eps}\coloneqq e^\eps/(e^\eps+C_{m,k}-1)$.
\end{proposition}
\begin{proof}
The domination property $P^{\otimes m}\le C_{m,k}\mu_{m,k}$ and the choice of $\lambda_{m,\eps}$ in \eqref{eq:NML_Mechanism} imply
$$\frac{C_{m,k}}{e^\eps+C_{m,k}-1}\mu_{m,k}\le\sM^{(m),\mathrm{NML}}_P\le\frac{C_{m,k}e^\eps}{e^\eps+C_{m,k}-1}\mu_{m,k}.$$
Therefore, $\sM^{(m),\mathrm{NML}}_P\le e^\eps\sM^{(m),\mathrm{NML}}_{P'}$ for every $P,P'\in\calP([k])$, proving $\eps$-LDP.

Also, note that the mixture representation of $\sM^{(m),\mathrm{NML}}_P$
for every $P\in\calP([k])$,
\begin{equation}\label{eq:TVIdentity_NML}
\tv(P^{\otimes m},\sM^{(m),\mathrm{NML}}_P)=\frac{C_{m,k}}{e^\eps+C_{m,k}-1}\tv(P^{\otimes m},\mu_{m,k}).
\end{equation}
This identity in turns implies that for any $P\in \calP([k])$
\begin{align*}
    \tv(P^{\otimes m},\sM^{(m),\mathrm{NML}}_P)&=\frac{C_{m,k}}{e^\eps+C_{m,k}-1} \tv(P^{\otimes m}, \mu_{m, k})\\
    & = \frac{C_{m,k}}{e^\eps+C_{m,k}-1} \Big[1-\sum_{y^m}\min\{P^{\otimes m}(y^m),\mu_{m,k}(y^m)\}\Big]\\
    &\leq \frac{C_{m,k}}{e^\eps+C_{m,k}-1} \Big[1-\frac1{C_{m,k}}\Big], 
\end{align*}
where the inequality comes from $P^{\otimes m}\le C_{m,k}\mu_{m,k}$. This upper bound is attained at point-mass inputs.  Indeed, if $P=\delta_i$ for some $i\in [k]$, then $P^{\otimes m}$ is concentrated on $(i,\ldots,i)$, whose NML distribution is $1/C_{m,k}$. Thus, $\tv(P^{\otimes m},\mu_{m,k})=1-1/C_{m,k}$, 
Therefore, we have 
\begin{equation}\label{eq:WorstCaseTV_NML_Discrete}
    \sup_{P\in\calP([k])}\tv(P^{\otimes m},\sM^{(m),\mathrm{NML}}_P)= \frac{C_{m,k}-1}{e^\eps+C_{m,k}-1}.
\end{equation}
For general $f$-divergences, the domination $P^{\otimes m}\le C_{m,k}\mu_{m,k}$ and the mixture representation imply
$$\sM^{(m),\mathrm{NML}}_P\ge\Big(\lambda_{m,\eps}+\frac{1-\lambda_{m,\eps}}{C_{m,k}}\Big)P^{\otimes m}=a_{m,\eps}P^{\otimes m}.$$
Hence the likelihood ratio $L=dP^{\otimes m}/d\sM^{(m),\mathrm{NML}}_P$ satisfies $0\le L\le a_{m,\eps}^{-1}$ and $\mathbb E_{\sM^{(m),\mathrm{NML}}_P}[L]=1$. Invoking Lemma~\ref{lem:densityRatioBddToDivBdd} establishes the upper bound in \eqref{eq:dependent-discrete-nml-f}. For $P=\delta_i$, the likelihood ratio equals $a_{m,\eps}^{-1}$ at $(i,\ldots,i)$ and zero elsewhere, indicating the equality holds.
\end{proof}

\subsection{Privacy budget and sampling complexity}
We next determine the asymptotic optimal privacy budget and sampling complexity achievable by dependent $m$-samplers. First, recall that Proposition~\ref{prop:nml-private-sampling} provides an explicit achievable minimax risk bound:
$$\calR_m(\eps,\calP([k]))\le\frac{C_{m,k}-1}{e^\eps+C_{m,k}-1}.$$
Although this bound need not be tight for finite $m$, it provides an explicit achievable privacy--accuracy tradeoff. In particular, it yields the following upper bound on the minimum privacy budget required to achieve TV error at most $\alpha$:
\begin{equation}\label{eq:dependent-discrete-eps-upper}
\eps_m^*(\alpha,\calP([k]))\le\left[\log\frac{(1-\alpha)(C_{m,k}-1)}{\alpha}\right]_+.
\end{equation}
The advantage of NML is revealed by the growth of the Shtarkov sum. For fixed $k$, its classical asymptotic expansion is
\begin{equation}\label{eq:dependent-shtarkov-asymptotic}
C_{m,k}=\left(\frac{m}{2\pi}\right)^{(k-1)/2}\frac{\pi^{k/2}}{\Gamma(k/2)}(1+o(1)),\qquad m\to\infty,
\end{equation}
where $\Gamma$ is the gamma function \cite{rissanen1996fisher,grunwaldroos2020mdl}. In particular,
$$\log C_{m,k}=\frac{k-1}{2}\log m+O_k(1).$$
Substituting this into \eqref{eq:dependent-discrete-eps-upper} shows that the NML sampler achieves TV approximation error $\alpha$ with privacy budget at most $(k-1)\log m/2+O_{k,\alpha}(1)$.
For comparison, the basic uniform mixture sampler \eqref{eq:dependent-uniform-sampler}, denoted by $\sM^{(m),U}$, has exact worst-case TV risk
$$\sup_{P\in\calP([k])}\tv(P^{\otimes m},\sM^{(m),U}_P)=\frac{k^m-1}{e^\eps+k^m-1},$$
with equality at point-mass inputs. Thus, the uniform mixture requires privacy budget $m\log k+O_{k,\alpha}(1)$ to achieve fixed joint accuracy $\alpha$, whereas the NML mixture requires only $(k-1)\log m/2+O_{k,\alpha}(1)$. The improvement follows simply from replacing the exponential domination constant $k^m$ by the polynomially-growing Shtarkov sum.

The NML construction therefore establishes an upper bound on the optimal privacy budget. To show that its logarithmic scaling is minimax-optimal, we next derive a matching converse that applies to every $\eps$-LDP $m$-sampler, regardless of its dependence structure.

\begin{theorem}\label{thm:dependent-discrete-capacity}
For every fixed $k\ge2$ and $\alpha\in(0,1)$, as $m\to\infty$
\begin{equation}\label{eq:dependent-discrete-eps-asymptotic}
\eps_m^*(\alpha,\calP([k]))=\frac{k-1}{2}\log m+O_{k,\alpha}(1).
\end{equation}
Consequently, as $\eps\to\infty$
\begin{equation}\label{eq:dependent-discrete-capacity-asymptotic}
m_\eps^*(\alpha,\calP([k]))=\exp\Big(\frac{2\eps}{k-1}+O_{k,\alpha}(1)\Big).
\end{equation}
\end{theorem}

\begin{proof}
First note that \eqref{eq:dependent-discrete-eps-upper} and \eqref{eq:dependent-shtarkov-asymptotic} together imply that 
$$\eps_m^*(\alpha,\calP([k]))\leq \frac{k-1}{2}\log m+O_{k,\alpha}(1).$$

For the converse, we first construct $L_m=\Omega(m^{(k-1)/2})$ input distributions whose product distributions can be distinguished with error probability at most $\delta<1-\alpha$. Then, using the LDP constraint and the TV accuracy requirement, we prove that $e^\eps\ge L_m(1-\delta-\alpha)$, which gives the desired result.

To formalize this, fix $\delta\in(0,1-\alpha)$. By Lemma~\ref{Lem:Discrete-product-distribution-packing}, for all sufficiently large $m$, there exist $L_m\ge c_{k,\delta}m^{(k-1)/2}$ distributions $P_1,\ldots,P_{L_m}\in\calP([k])$ and pairwise disjoint decoding regions $E_1,\ldots,E_{L_m}\subseteq[k]^m$ satisfying
$$P_i^{\otimes m}(E_i)\ge1-\delta,\qquad i\in[L_m],$$
where $c_{k,\delta}>0$ is independent of $m$.

Now suppose $\calR_m(\eps,\calP([k]))\le\alpha$. By the definition of the minimax risk, for every $\xi>0$, there exists an $\eps$-LDP $m$-sampler $\sM^{(m)}$ such that
$$\sup_{P\in\calP([k])}\tv(P^{\otimes m},\sM_P^{(m)})\le\alpha+\xi.$$
Consequently, for every $i\in[L_m]$,
$$\sM^{(m)}_{P_i}(E_i)\ge P_i^{\otimes m}(E_i)-\alpha-\xi\ge1-\delta-\alpha-\xi.$$
Since the events $E_1,\ldots,E_{L_m}$ are pairwise disjoint and the output distributions $\sM^{(m)}_{P_i}$ satisfy the $\eps$-LDP constraint, Lemma~\ref{Lem:Private-incidence-bound} gives
$$\frac1{L_m}\sum_{i=1}^{L_m}\sM^{(m)}_{P_i}(E_i)\le\frac{e^\eps}{L_m-1+e^\eps}\le\frac{e^\eps}{L_m}.$$
Fix any reference input $P_0\in\calP([k])$. By $\eps$-LDP and the disjointness of the decoding regions, we have 
$$L_m(1-\delta-\alpha-\xi)\le\sum_{i=1}^{L_m}\sM^{(m)}_{P_i}(E_i)\le e^\eps\sum_{i=1}^{L_m}\sM^{(m)}_{P_0}(E_i)\le e^\eps.$$
Since $\xi>0$ is arbitrary, letting $\xi\downarrow0$ yields
$$e^\eps\ge L_m(1-\delta-\alpha),$$
implying 
$$\eps\ge\log L_m+\log(1-\delta-\alpha)\ge\frac{k-1}{2}\log m-O_{k,\alpha}(1).$$
Since this inequality holds whenever $\calR_m(\eps,\calP([k]))\le\alpha$, taking the infimum over such privacy budgets establishes the desired lower bound on $\eps_m^*(\alpha,\calP([k]))$.

Together with the upper bound, we therefore obtain
$$\frac{k-1}{2}\log m-O_{k,\alpha}(1) \leq \eps_m^*(\alpha,\calP([k]))\leq \frac{k-1}{2}\log m+O_{k,\alpha}(1).$$
Finally, write $B_m\coloneqq\eps_m^*(\alpha,\calP([k]))$ and $a_0\coloneqq(k-1)/2$. The preceding result implies that, for some constants $K_-,K_+>0$ and all sufficiently large $m$,
$$a_0\log m-K_-\le B_m\le a_0\log m+K_+.$$
Moreover, $B_m$ is nondecreasing in $m$, since marginalizing an $(m+1)$-sampler preserves $\eps$-LDP and cannot increase TV error. The upper bound on $B_m$ shows that every sufficiently large integer $m$ satisfying $a_0\log m+K_+<\eps$ is feasible, whereas the lower bound shows that every integer satisfying $a_0\log m-K_->\eps$ is infeasible. Consequently, the optimal sampling complexity satisfies
$$\exp\Big(\frac{\eps-K_+}{a_0}\Big)-O(1)\le m_\eps^*(\alpha,\calP([k]))\le\exp\Big(\frac{\eps+K_-}{a_0}\Big)+O(1).$$
Since $a_0=(k-1)/2$, this proves \eqref{eq:dependent-discrete-capacity-asymptotic}.
\end{proof}

Theorem~\ref{thm:dependent-discrete-capacity} establishes the optimal asymptotic scaling of the optimal privacy budget and sampling complexity, even though the exact minimax risk $\calR_m(\eps,\calP([k]))$ remains uncharacterized. In particular, comparing this theorem with Corollary~\ref{cor:independent-capacity}, the optimal privacy budget decreases from order $m\log m$ under independent sampling to order $\log m$ under dependent sampling. Equivalently, while the independent sampling complexity grows as $\Theta(\eps/\log\eps)$, the optimal dependent sampling complexity grows exponentially with $\eps$. The following example shows the extent of this improvement in a toy setting. 
\begin{example}
Consider $\calP([3])$ with $\eps=8$ and target joint TV error $\alpha=0.1$. By the exact independent minimax formula, $\calR_2^{\mathsf{iid}}(8,\calP([3]))\approx0.069425$, whereas $\calR_3^{\mathsf{iid}}(8,\calP([3]))\approx0.323190$. Hence $m_8^{*,\mathsf{iid}}(0.1,\calP([3]))=2$. In contrast, direct evaluation of the Shtarkov sum gives $C_{309,3}\approx331.70$ and $C_{310,3}\approx332.74$. The dependent NML sampler therefore achieves joint TV error approximately $0.0999$ for $m=309$, below the prescribed tolerance. Consequently,
$$m_8^{*,\mathsf{iid}}(0.1,\calP([3]))=2,\qquad m_8^*(0.1,\calP([3]))\ge309.$$
Thus, at the same privacy budget and joint accuracy requirement, dependence permits at least $\times 154$ as many samples. This finite-parameter example follows from the exact risk expressions, independently of the asymptotic approximation in Theorem~\ref{thm:dependent-discrete-capacity}.
\end{example}

\begin{remark} Although the NML distribution is minimax-optimal for pointwise log-loss regret as shown in \eqref{eq:NMLminimax_optiamlity}, the corresponding private sampler need not be minimax-optimal. To see this, consider $k=2$, $m=2$, and $\eps=0$. It can be shown that $C_{2,2}=5/2$, and thus Proposition~\ref{prop:nml-private-sampling} shows that the NML sampler has worst-case TV risk $3/5$. In contrast, consider the input-independent distribution $Q=\frac12\delta_{(1,1)}+\frac12\delta_{(2,2)}$, which defines a $0$-LDP $2$-sampler. For any $P\in\calP([2])$, writing $P(1)=p$, we have
$$\tv(P^{\otimes2},Q)=1-\min\{p^2,1/2\}-\min\{(1-p)^2,1/2\}\le\frac12,$$
with equality at $p=0$ or $p=1$. Moreover, any $0$-LDP sampler has an input-independent output distribution $Q'$, and hence
$$\sup_{P\in\calP([2])}\tv(P^{\otimes2},Q')\ge\max\{1-Q'(1,1),1-Q'(2,2)\}\ge\frac12.$$
Therefore, $\calR_2(0,\calP([2]))=1/2<3/5$, showing that the NML sampler need not attain the exact minimax risk. Nevertheless, Theorem~\ref{thm:dependent-discrete-capacity} establishes that it achieves the optimal asymptotic scaling of the privacy budget and sampling complexity.
\end{remark}

\section{Dependent multi-sampling: Continuous Distributions}
\label{subsec:dependent-continuous}
We now focus on the class $\calP_{c_1,c_2,h}$ with $0\le c_1<1<c_2<\infty$, and recall that $H$ is the reference distribution with density $h$. Although the NML construction extends naturally to continuous alphabets \cite{shtarkov1987universal,rissanen1996fisher}, the immediate domination bound $P^{\otimes m}\le c_2^mH^{\otimes m}$ for every $P\in\calP_{c_1,c_2,h}$ is already optimal: no common reference distribution yields a smaller domination constant than $c_2^m$; see Appendix~\ref{app:optimality} for a proof. Applying the common-reference construction in \eqref{eq:dependent-common-reference} therefore yields the $\eps$-LDP $m$-sampler
\begin{equation}\label{eq:dependent-reference-sampler}
\sM^{(m),H}_P=\frac{e^\eps-1}{e^\eps+c_2^m-1}P^{\otimes m}+\frac{c_2^m}{e^\eps+c_2^m-1}H^{\otimes m}.
\end{equation}
This sampler is particularly simple to implement: a single random choice determines whether all $m$ samples are drawn independently from $P$ or from $H$, thereby inducing dependence among the released samples. As we show below, this construction is minimax optimal simultaneously for all $f$-divergences when $c_1=0$.

However, this sampler does not exploit the lower density bound $p\ge c_1h$. Indeed, when $c_1>0$ and $\eps\ge m\log(c_2/c_1)$, the identity $m$-sampler is already $\eps$-LDP and achieves zero risk, whereas the common-reference sampler continues to mix $P^{\otimes m}$ with $H^{\otimes m}$ for every finite $\eps$. This motivates a construction that modifies the target distribution only to the extent necessary to satisfy the privacy constraint. Observe that an $m$-sampler is $\eps$-LDP whenever its output densities relative to $H^{\otimes m}$ lie in a common interval $[b,e^\eps b]$ for some $b>0$. We therefore seek to approximate $P^{\otimes m}$ within this density-constrained class, leading to a natural extension of the clipping single-sampler in \eqref{eq:continuous-clipping}. Rather than clipping the individual likelihood-ratio factors, we clip the joint likelihood ratio, thereby allowing dependence among the released samples.

The following theorem establishes the TV minimax optimality of this construction with an appropriately chosen $b$. Remarkably, the minimax risk is determined entirely by the two-level input distributions whose densities relative to $H$ take only the values $c_1$ and $c_2$, reducing the original minimax problem to a one-dimensional optimization.

\begin{theorem}\label{thm:dependent-continuous-positive-exact}
Let $0\le c_1<1<c_2<\infty$, $m\ge1$, and $\eps\ge0$. Set $\tau=(1-c_1)/(c_2-c_1)$, and let $Z_m$ be the product of $m$ independent random variables taking values $c_1$ and $c_2$ with probabilities $1-\tau$ and $\tau$, respectively.\footnote{One can equivalently view $Z_m$ as the following. Let $B_1,\ldots,B_m$ be independent samples from $\Ber(\tau)$. Then, we have $Z_m=c_2^{\sum_i B_i}c_1^{m-\sum_i B_i}$.} Then
$$\calR_m(\eps,\calP_{c_1,c_2,h})=\min_{e^{-\eps}\le b\le1}\max\big\{\bbE[(b-Z_m)_+],\,\bbE[(Z_m-e^\eps b)_+]\big\}.$$
For any minimizing $b$, a minimax-optimal $m$-sampler has output density relative to $H^{\otimes m}$ given by
$$\frac{d\sM_P^{(m)}}{dH^{\otimes m}}=\operatorname{clip}\Big(\frac{L_P}{r_P};\,b,e^\eps b\Big),\qquad L_P=\frac{dP^{\otimes m}}{dH^{\otimes m}},$$
where $r_P>0$ is chosen so that the output density integrates to one.
\end{theorem}
The proof is given in Appendix~\ref{app:ProofThm_dependent-continuous-positive-exact}.
Theorem~\ref{thm:dependent-continuous-positive-exact} provides a unified characterization of the minimax TV risk over $\calP_{c_1,c_2,h}$, regardless of whether $c_1=0$ or $c_1>0$. The two terms in the minimax risk characterize the probability mass that the common lower and upper density bounds force the sampler to add and remove, respectively. While the former is nondecreasing in $b$, the latter is nonincreasing, thus reducing the minimax problem over all $\eps$-LDP $m$-samplers to a one-dimensional optimization. The risk is zero exactly when the band can contain the full range $[c_1^m,c_2^m]$, which requires $\eps\ge m\log(c_2/c_1)$.
Moreover, the optimal $m$-sampler extends the clipping samplers of \cite{park2024exactly}, given in \eqref{eq:continuous-clipping} from single-sampling to multi-sampling by clipping the joint likelihood ratio rather than the individual likelihood ratios.  To see thus, suppose $c_2>e^\eps c_1$ (otherwise the minimax risk is zero). Since $Z_1$ takes values $c_1$ and $c_2$ with probabilities $1-\tau$ and $\tau$, respectively, the minimax risk reduces to
$$\min_{e^{-\eps}\le b\le1}\max\big\{(1-\tau)(b-c_1)_+,\,\tau(c_2-e^\eps b)_+\big\}.$$
Since the first term is nondecreasing in $b$ and the second is nonincreasing, the minimum is attained when $(1-\tau)(b-c_1)=\tau(c_2-e^\eps b)$. Using $(1-\tau)c_1+\tau c_2=1$, we obtain the minimizing $b$ is given by $(1+(e^\eps-1)\tau)^{-1}$ which is precisely equal to $b_\eps$ given \eqref{eq:continuous-parameters}. Thus, for $m=1$, our clipping sampler recovers the optimal single-sampler of \cite{park2024exactly}.

\begin{remark}
The clipping sampler in Theorem~\ref{thm:dependent-continuous-positive-exact} is well-defined, regardless of the choice of the minimizing $b$ and the normalizing constant $r_P$. To see this, let $A(b)=\bbE[(b-Z_m)_+]$ and $B(b)=\bbE[(Z_m-e^\eps b)_+]$. Since $A$ is strictly increasing wherever it is positive and $B$ is strictly decreasing wherever it is positive, the minimizing $b$ is unique whenever the minimax risk is positive. If the minimax risk is zero, the set of minimizers is precisely $[e^{-\eps}c_2^m,c_1^m]$, and every such $b$ yields the identity $m$-sampler $\sM_P^{(m)}=P^{\otimes m}$. Moreover, for any fixed minimizing $b$, suppose $r_P\le r'_P$ are two admissible normalizing constants. By monotonicity of the clipping function,
$$\operatorname{clip}\Big(\frac{L_P}{r'_P};b,e^\eps b\Big)\le\operatorname{clip}\Big(\frac{L_P}{r_P};b,e^\eps b\Big).$$
Since both sides integrate to one with respect to $H^{\otimes m}$, they must coincide $H^{\otimes m}$-almost surely. Thus, the resulting sampling distribution is independent of the choice of both $b$ and $r_P$.
\end{remark}

While Theorem~\ref{thm:dependent-continuous-positive-exact} provides an optimal $m$-sampler that achieves the TV minimax risk, this sampler turns out to admit an interesting interpretation in terms of projections of general $f$-divergences. Specifically, for a fixed minimizing $b$, the sampling distribution $\sM_P^{(m)}$ corresponds to the projection of $P^{\otimes m}$ onto the set of probability distributions whose densities relative to $H^{\otimes m}$ are bounded between $b$ and $e^\eps b$. Remarkably, this projection is independent of the choice of $f$-divergence.

\begin{proposition}\label{prop:dependent-f-projection}
Let $\sM^{(m)}$ be the clipping sampler in Theorem~\ref{thm:dependent-continuous-positive-exact} associated with a minimizing $b$, and define
\begin{equation}\label{eq:Q_b}
    \calQ_b\coloneqq\left\{Q\in\calP((\bbR^d)^m):Q\ll H^{\otimes m},\ b\le\frac{dQ}{dH^{\otimes m}}\le e^\eps b\right\},
\end{equation}
where the inequalities hold $H^{\otimes m}$-almost surely. Then, for every $P\in\calP_{c_1,c_2,h}$,
$$D_f(P^{\otimes m}\|\sM_P^{(m)})=\inf_{Q\in\calQ_b}D_f(P^{\otimes m}\|Q)$$
simultaneously for all $f$-divergences.
\end{proposition}
The proof is given in Appendix~\ref{app:Proof_dependent-f-projection}. This proposition extends the $f$-divergence projection property established for optimal single-samplers in \cite[Proposition~3.4]{park2024exactly} to the optimal $m$-samplers. In particular, rather than projecting each marginal separately, our clipping sampler projects the entire product distribution $P^{\otimes m}$ onto a common density band. The proposition shows that, once the density band is fixed, the optimal sampling distribution is independent of the choice of $f$-divergence.

Proposition~\ref{prop:dependent-f-projection} also reveals that, while the clipping sampler in Theorem~\ref{thm:dependent-continuous-positive-exact} is designed to achieve the TV minimax risk, its pointwise optimality within $\calQ_b$ is independent of the choice of $f$-divergence. As we show next, when $c_1=0$, this optimality extends beyond $\calQ_b$ to global minimax optimality over all $\eps$-LDP $m$-samplers. Moreover, in this case, a simpler common-reference sampler attains the same minimax risk without requiring the computation of normalizing constant $r_P$.

\subsection{Class of vanishing densities }
Although Theorem~\ref{thm:dependent-continuous-positive-exact} provides an exact characterization of the minimax TV risk and identifies a minimax-optimal $m$-sampler, implementing the clipping sampler requires computing the input-dependent normalizing constant $r_P$, which generally involves solving an integral equation over $(\bbR^d)^m$. When $c_1=0$, however, we can circumvent this computation by using a simpler sampler. The key observation is that, unlike the case $c_1>0$, where $Z_m$ takes $m+1$ distinct values, $Z_m$ takes only two values, $0$ and $c_2^m$, when $c_1=0$, regardless of $m$. This simplification not only yields a closed-form expression for the minimax TV risk but also allows us to extend the minimax characterization to all $f$-divergences.

In particular, the common-reference sampler in \eqref{eq:dependent-reference-sampler}, which coincides with the NML $m$-sampler for this class, is minimax optimal simultaneously for all $f$-divergences when $c_1=0$. Thus, both the clipping sampler and the common-reference sampler attain the same minimax risk for every $f$-divergence. Nevertheless, the clipping sampler provides a better \textit{pointwise} approximation: its approximation error is no larger than that of the common-reference sampler for every input distribution $P\in\calP_{0,c_2,h}$ and every $f$-divergence. For ease of reference, we rewrite the common-reference sampler in \eqref{eq:dependent-reference-sampler} as
\begin{equation}\label{eq:dependent-continuous-mixture}
\sM^{(m),H}_P=\zeta_{m,\eps}P^{\otimes m}+(1-\zeta_{m,\eps})H^{\otimes m},
\end{equation}
where $\zeta_{m,\eps}=(e^\eps-1)/(e^\eps+c_2^m-1)$.
The following theorem establishes the minimax optimality of both samplers and their pointwise comparison.

\begin{theorem}\label{thm:dependent-continuous-zero-exact}
Let $\calP=\calP_{0,c_2,h}$ with $c_2>1$. For every $m\ge1$, $\eps\ge0$, and $f$-divergence $D_f$, we have 
\begin{equation}\label{eq:dependent-continuous-zero-f}
\calR_{m,f}(\eps,\calP_{0,c_2,h})=s_{m,\eps}f(s_{m,\eps}^{-1})+(1-s_{m,\eps})f(0),
\end{equation}
where $$s_{m,\eps}=\frac{e^\eps}{e^\eps+c_2^m-1}.$$
Both the clipping sampler in Theorem~\ref{thm:dependent-continuous-positive-exact} with $b=c_2^m/(e^\eps+c_2^m-1)$, and the common-reference sampler given in \eqref{eq:dependent-continuous-mixture} are minimax-optimal simultaneously for all $f$-divergences. Moreover, for every $P\in\calP_{0,c_2,h}$, the clipping sampler incurs no larger $f$-divergence loss than the common-reference sampler. 
\end{theorem} 
This theorem~\ref{thm:dependent-continuous-zero-exact}, whose proof is given in Appendix~\ref{app:ProofThm_ependent-continuous-zero-exact}, in particular yields 
\begin{equation}\label{eq:dependent-continuous-zero-tv}
\calR_m(\eps,\calP_{0,c_2,h})=\frac{c_2^m-1}{e^\eps+c_2^m-1}.
\end{equation}
Unlike the discrete NML construction, which need not be minimax-optimal for finite $m$, the common-reference sampler for $\calP_{0,c_2,h}$ is exactly minimax-optimal for all $f$-divergences.

The exact minimax risk can now be inverted to characterize both privacy budget and sampling complexity.

\begin{corollary}\label{cor:dependent-continuous-zero-capacity}
For every $c_2>1$, $\alpha\in(0,1)$, and $m\ge1$,
\begin{equation}\label{eq:dependent-continuous-zero-eps}
\eps_m^*(\alpha,\calP_{0,c_2,h})=\Big[\log\frac{(1-\alpha)(c_2^m-1)}{\alpha}\Big]_+.
\end{equation}
Moreover, for every $\eps\ge0$,
\begin{equation}\label{eq:dependent-continuous-zero-capacity}
m_\eps^*(\alpha,\calP_{0,c_2,h})=\Big\lfloor\frac{\log\big(1+\frac{\alpha}{1-\alpha}e^\eps\big)}{\log c_2}\Big\rfloor.
\end{equation}
In particular, as $m\to\infty$ and $\eps\to\infty$, respectively,
$$\eps_m^*(\alpha,\calP_{0,c_2,h})=m\log c_2+O_{c_2,\alpha}(1),\qquad m_\eps^*(\alpha,\calP_{0,c_2,h})=\frac{\eps}{\log c_2}+O_{c_2,\alpha}(1).$$
\end{corollary}
\begin{proof}
By \eqref{eq:dependent-continuous-zero-tv}, the condition $\calR_m(\eps,\calP_{0,c_2,h})\le\alpha$ is equivalent to $(1-\alpha)(c_2^m-1)\le\alpha e^\eps.$ Solving this inequality for $\eps\ge0$ gives \eqref{eq:dependent-continuous-zero-eps}. Solving it for integer $m\ge1$, with the convention that an empty feasible set has complexity zero, gives \eqref{eq:dependent-continuous-zero-capacity}. For the asymptotic results, note that $\log(c_2^m-1)=m\log c_2+\log(1-c_2^{-m})=m\log c_2+o(1)$ as $m\to\infty$, so the positive part in \eqref{eq:dependent-continuous-zero-eps} is eventually inactive. Similarly, as $\eps\to\infty$,
$$\log\Big(1+\frac{\alpha}{1-\alpha}e^\eps\Big)=\eps+\log\frac{\alpha}{1-\alpha}+o(1),$$
proving the asymptotic for $m^*_\eps(\alpha, \calP_{0, c_2, h})$. 
\end{proof}

\subsection{Class of non-vanishing densities }
We now consider the case $c_1>0$. Unlike the case $c_1=0$, the minimax TV risk in Theorem~\ref{thm:dependent-continuous-positive-exact} does not generally admit a simple closed-form expression. Although the optimal parameter $b$ in the clipping sampler from Proposition~\ref{prop:dependent-f-projection} can be computed efficiently via bisection, the resulting characterization does not directly lend itself to asymptotic analysis. We therefore derive upper and lower bounds on the minimax TV risk that allow us to characterize both the optimal privacy budget and sampling complexity up to an $O(1)$ additive error.

\begin{proposition}\label{prop:dependent-continuous-risk-bounds}
Under the assumptions of Theorem~\ref{thm:dependent-continuous-positive-exact}, for any $b\in[e^{-\eps},1]$, we have
$$\min\{A(b),B(b)\}\le\calR_m(\eps,\calP_{c_1,c_2,h})\le\max\{A(b),B(b)\},$$
where $A(b)=\bbE[(b-Z_m)_+]$ and $B(b)=\bbE[(Z_m-e^\eps b)_+]$.
\end{proposition}

\begin{proof}
The upper bound follows immediately from Theorem~\ref{thm:dependent-continuous-positive-exact}. To establish the lower bound, note that $A$ is nondecreasing and $B$ is nonincreasing. Thus, for any $v\in[e^{-\eps},1]$, if $v\ge b$, then $A(v)\ge A(b)$, whereas if $v\le b$, then $B(v)\ge B(b)$. In either case, we have
$$\max\{A(v),B(v)\}\ge\min\{A(b),B(b)\}.$$
Minimizing over $v\in[e^{-\eps},1]$ and invoking Theorem~\ref{thm:dependent-continuous-positive-exact} completes the proof.
\end{proof}
When $c_1=0$, the upper and lower bounds match at $b=c_2^m/(e^\eps+c_2^m-1)$ and recover the minimax TV risk $\calR_m(\eps,\calP_{0,c_2,h})$ given in \eqref{eq:dependent-continuous-zero-tv}.
In general, the gap between the upper and lower bounds in Proposition~\ref{prop:dependent-continuous-risk-bounds} is $|A(b)-B(b)|=|\bbE[\operatorname{clip}(Z_m;b,e^\eps b)]-1|$. Since $\bbE[Z_m]=1$, we have $A(e^{-\eps})\le B(e^{-\eps})$ and $A(1)\ge B(1)$. Moreover, $A$ and $B$ are continuous and, wherever positive, strictly increasing and strictly decreasing, respectively. Consequently, every minimizing $b$ satisfies $A(b)=B(b)$ and hence the gap vanishes at every minimizer, which is unique whenever the minimax risk is positive. Thus, the proposition provides a readily computable approximation of the minimax risk with a certified error, without requiring the exact solution of the optimization in Theorem~\ref{thm:dependent-continuous-positive-exact}. Since $Z_m$ takes at most $m+1$ distinct values, both bounds can be evaluated efficiently. Beyond its computational utility, the proposition allows us to characterize the asymptotic behavior of the minimax risk without determining the minimizing $b$. In particular, as demonstrated in the following theorem, when $c_1>0$, an appropriate choice of $b$ yields bounds that differ by $O(m^{-1/2})$, leading to sharp asymptotic characterizations of both the privacy budget and sampling complexity up to an $O(1)$ additive error.
To state these results, for $c_1>0$, we define
\begin{equation}\label{eq:dependent-continuous-Dstar}
D_*\coloneqq\frac{c_2(1-c_1)\log c_2+c_1(c_2-1)\log c_1}{c_2-c_1}.
\end{equation}
By Lemma~\ref{lem:densityRatioBddToDivBdd}, we have $D_{\kl}(P\|H)\le D_*$ for every $P\in\calP_{c_1,c_2,h}$, with equality for any $P_A$ with density $p_A=c_2h\mathbf1_A+c_1h\mathbf1_{A^c}$, where $H(A)=\tau$. Thus,
$$D_*=\sup_{P\in\calP_{c_1,c_2,h}}D_{\kl}(P\|H).$$
In particular, $0<D_*<\log c_2<\log(c_2/c_1)$.

\begin{theorem}\label{thm:dependent-continuous-capacity}
Fix $0<c_1<1<c_2<\infty$. For every $z\in\bbR$,
\begin{equation}\label{eq:dependent-continuous-gaussian}
\calR_m(mD_*+z\sqrt m,\calP_{c_1,c_2,h})=1-\Phi(z/\sqrt{V_*})+O(m^{-1/2}),
\end{equation}
where $V_*=w(1-w)\log^2(c_2/c_1)$, $w\coloneqq c_2\tau$, and $\Phi$ is the standard Gaussian CDF.  For any fixed $\alpha\in(0,1)$, as $m\to\infty$,
\begin{equation}\label{eq:dependent-continuous-positive-eps}
\eps_m^*(\alpha,\calP_{c_1,c_2,h})=mD_*+\sqrt{mV_*}\,\Phi^{-1}(1-\alpha)+O(1).
\end{equation}
Equivalently, as $\eps\to\infty$,
\begin{equation}\label{eq:dependent-continuous-positive-capacity}
m_\eps^*(\alpha,\calP_{c_1,c_2,h})=\frac{\eps}{D_*}-\frac{\sqrt{V_*}\,\Phi^{-1}(1-\alpha)}{D_*^{3/2}}\sqrt\eps+O(1).
\end{equation}
\end{theorem}
The proof is given deferred to Appendix~\ref{app:ProofThm_dependent-continuous-capacity}. This theorem highlights the advantage of clipping over the common-reference sampler when $c_1>0$. Indeed, the worst-case TV risk of the common-reference sampler in \eqref{eq:dependent-continuous-mixture} is
$$\frac{c_2^m}{e^\eps+c_2^m-1}\sup_{P\in\calP_{c_1,c_2,h}}\tv(P^{\otimes m},H^{\otimes m}).$$
Since $\tv(P^{\otimes m},H^{\otimes m})\to1$ as $m\to\infty$ for any fixed $P\ne H$, this risk is asymptotically $(1+o(1))/(1+e^\eps/c_2^m)$. Hence, at any fixed TV accuracy $\alpha\in(0,1)$, the common-reference sampler requires a privacy budget of $m\log c_2+O(1)$, whereas the clipping sampler requires only $mD_*+O(\sqrt m)$, with $D_*<\log c_2$. Thus, the common-reference sampler, while minimax optimal when $c_1=0$, is asymptotically suboptimal when $c_1>0$.

Moreover, Theorem~\ref{thm:dependent-continuous-capacity} also shows that the leading privacy cost of optimal dependent sampling complexity is governed by the largest KL divergence from the reference distribution $H$, rather than by the largest pointwise likelihood ratio. In particular, since $D_*<\log(c_2/c_1)$, comparison with Proposition~\ref{prop:continuous-positive-capacity} gives
$$\lim_{\eps\to\infty}\frac{m_\eps^*(\alpha,\calP_{c_1,c_2,h})}{m_\eps^{*,\mathsf{iid}}(\alpha,\calP_{c_1,c_2,h})}=\frac{\log(c_2/c_1)}{D_*}>1.$$
Thus, dependence provides a strict asymptotic improvement in sampling complexity even when both optimal privacy budgets grow linearly with $m$.

\section{Private Multi-Sampling for Downstream Statistical Learning}
\label{sec:learning-applications}

In this section, we investigate the advantages of private multi-sampling over user-level differential privacy \cite{ghazi2021user,bassily2023user,learning_userpriv,acharya2023discrete}.  A locally private sampler receives $P$ directly, whereas a user-level LDP mechanism observes $n$ independent samples $X^n\sim P^{\otimes n}$ and protects the entire input block under a single privacy budget $\eps$. We first bound the difference between the two minimax joint-TV risks and illustrate the finite-$n$ comparison on the binary simplex. We then compare the downstream utility of explicit procedures on the UCI Adult dataset~\cite{becker1996adult}.

\begin{figure*}[t]
\centering
\includegraphics[width=\textwidth]{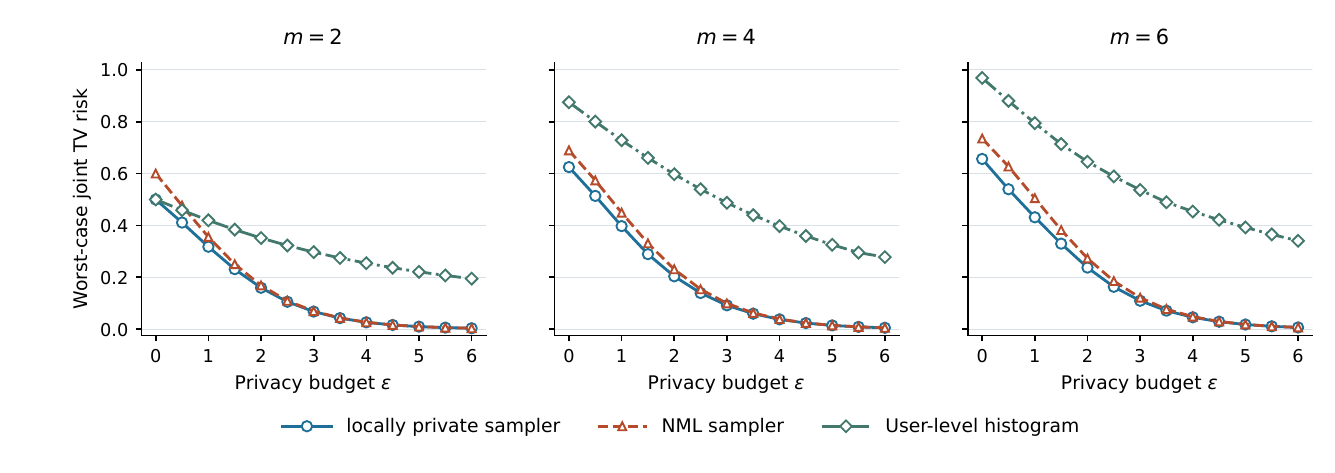}
\caption{Worst-case joint-TV risk versus privacy budget on $\calP([2])$ for $m=2,4,6$ and $n=10m$. The locally private sampler gives the distribution-input minimax risk. The NML sampler and the user-level histogram give the risks of the corresponding constructions. User-level histogram acts on $n=10m$ i.i.d.\ samples, whereas the locally private sampler receives $P$ directly.}
\label{fig:full-simplex-nml-epsilon}
\end{figure*}
\subsection{The Value of Distributional Information}
\label{subsec:distributional-information}

We compare locally private multi-sampling with user-level LDP \cite{AcharyaLiuSun2023,PlaVonoRichard2025} on $\calP([k])$. In the user-level model, a mechanism $W:[k]^n\to\calP([k]^m)$ observes $X^n\sim P^{\otimes n}$. We say that $W$ is user-level $\eps$-LDP if, for all $x^n,\widetilde x^n\in[k]^n$ and $A\subseteq[k]^m$,
\begin{equation}\label{eq:UserLevel_LDP}
    W(A|x^n)\le e^\eps W(A|\widetilde x^n).
\end{equation}
Writing $Q_{P,W}^{(m)}=P^{\otimes n}W$ for the output distribution of the mechanism $W$, we define the minimax joint-TV risk by
$$\calR_{n,m}^{\mathsf{ULDP}}(\eps,\calP([k]))\coloneqq\inf_{W:\,\text{user-level } \eps\text{-LDP}}~\sup_{P\in\calP([k])}~\tv(Q_{P,W}^{(m)},P^{\otimes m}).$$
\begin{theorem}\label{thm:uldp-finite-input}
For every $k\ge2$, $n\ge m\ge1$, and $\eps\ge0$,
\begin{equation}\label{eq:uldp-finite-input}
0\le \calR_{n,m}^{\mathsf{ULDP}}(\eps,\calP([k]))-\calR_m(\eps,\calP([k]))
\le 1-\frac{(n)_m}{n^m}\le \frac{\binom m2}{n},
\end{equation}
where $(n)_m=n(n-1)\cdots(n-m+1)$.
\end{theorem}

\begin{figure*}[t]
\centering
\includegraphics[width=\textwidth]{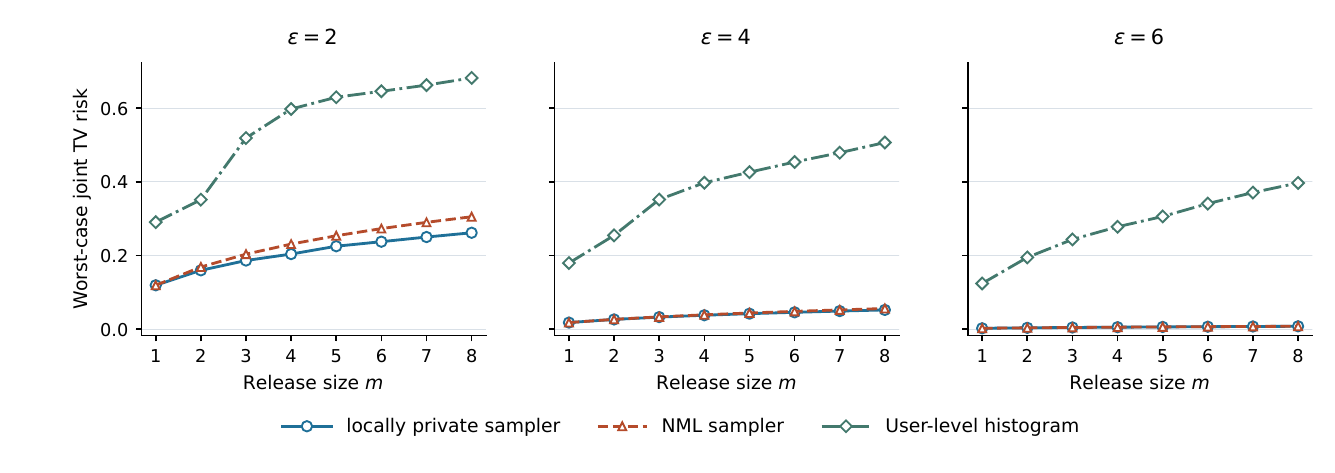}
\caption{Worst-case joint-TV risk versus release size on $\calP([2])$ for $\eps=2,4,6$. The input size of the user-level histogram varies with the release size according to $n=10m$.}
\label{fig:full-simplex-nml-m}
\end{figure*}
Theorem~\ref{thm:uldp-finite-input}, whose proof is given in Appendix~\ref{app:ProofThm_uldp-finite-input}, shows that, for fixed $m$, locally private multi-sampling corresponds to the $n\to\infty$ limit of user-level LDP in minimax joint-TV risk, uniformly over $\eps\ge0$. The approximation error is controlled by the probability of a collision when drawing $m$ indices with replacement from the input block.

To illustrate the finite-$n$ comparison, we focus on the binary simplex $\calP([2])=\{\operatorname{Ber}(\theta):\theta\in[0,1]\}$ and set $n=10m$. In this case, the minimax risks $\calR_m(\eps, \calP([2]))$ can be computed numerically using linear optimization; its formulations and numerical procedure are detailed in Appendix~\ref{app:experiment}. We also evaluate the dependent NML private $m$-sampler developed in Section~\ref{sec:dependent-discrete}. In particular, we know from Proposition~\ref{prop:nml-private-sampling} that the achievable worst-case TV risk for $\eps$-LDP NML $m$-sampler is exactly $\frac{C_{m,2}-1}{e^\eps+C_{m,2}-1}$, where $C_{m,2}$ is the Shtarkov sum given as  
$$C_{m,2}=\sum_{j=0}^m\binom mj\Big(\frac jm\Big)^j\Big(1-\frac jm\Big)^{m-j}.$$
As a user-level baseline, we use the single-user private histogram estimation of Liu et al.~\cite{liu_discrete_dist_user} with synthetic sampling as post-processing. We add independent Laplace noise of scale $2/\eps$ to the coordinates of $\widehat P_{X^n}$, project the result onto the probability simplex in Euclidean distance, and draw $m$ independent samples from this projected histogram. The scale follows from the $\ell_1$ sensitivity $2$ under replacement of the entire block. On the binary simplex at $\eps=0$, we use the limit as $\eps\downarrow0$, which releases an all-zero or all-one vector with equal probability, independently of the input.

Figures~\ref{fig:full-simplex-nml-epsilon} and \ref{fig:full-simplex-nml-m} compare the locally private minimax risk with the worst-case risks of the NML sampler and the user-level Laplace histogram. For example, at $m=6$ and $\eps=3$, the three plotted risks are approximately $0.109775$, $0.121376$, and $0.536867$, respectively.

\begin{figure*}[t]
\centering
\includegraphics[width=\textwidth]{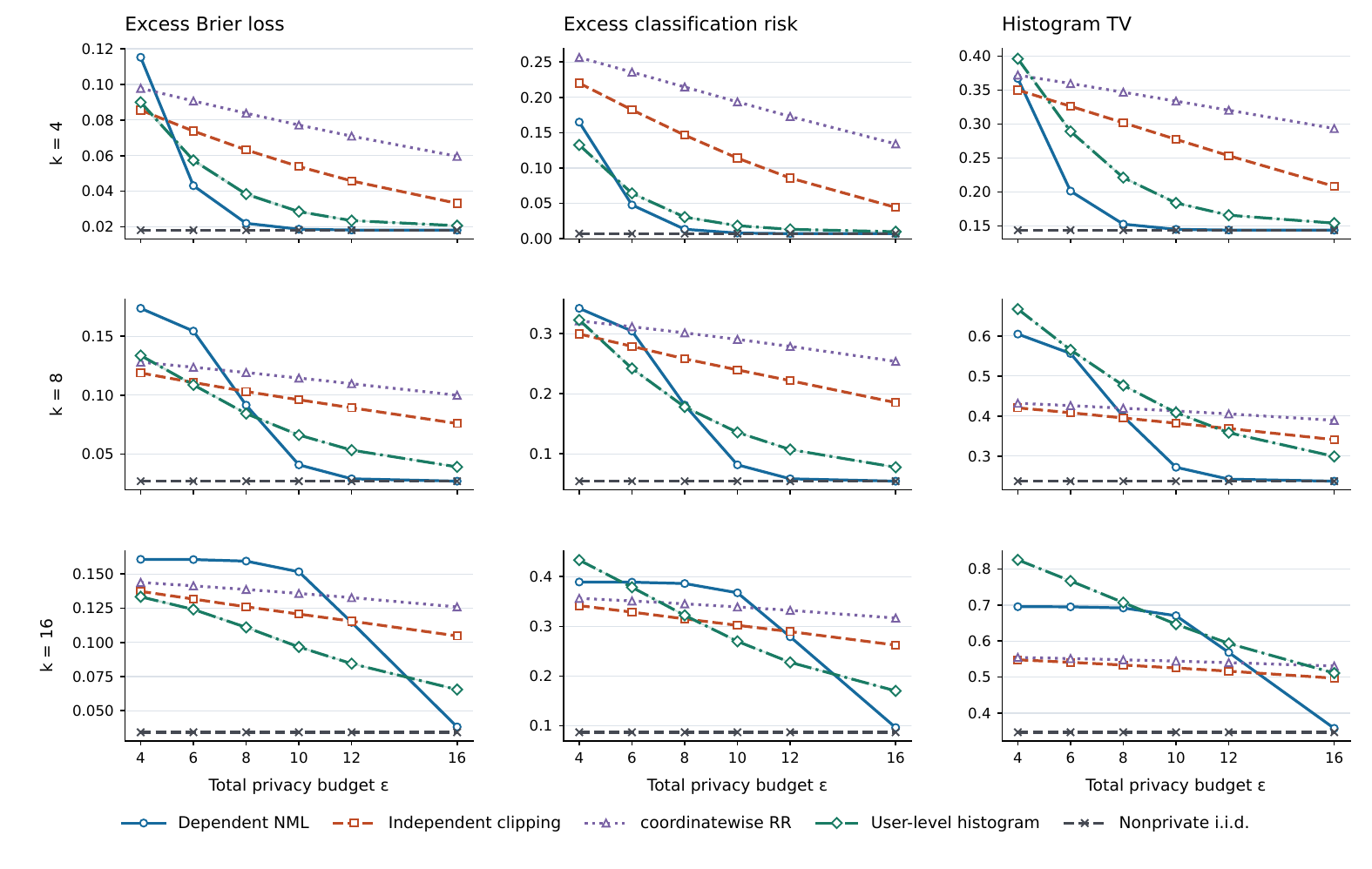}
\caption{Downstream utility on Adult at fixed release size $m=16$, varying the total privacy budget $\eps$. Rows correspond to $k=4,8,16$. Columns report excess Brier loss, excess $0$--$1$ risk, and released-histogram TV error under $P_{\rm ref}$. The private samplers receive $P_{\rm ref}$ directly. The Laplace histogram uses all $n=10m=160$ input records, and coordinatewise randomized response uses the first $m$. Shading shows pointwise $95\%$ Monte Carlo intervals for the Laplace histogram.}
\label{fig:adult-fixed-m}
\end{figure*}
\subsection{Downstream Utility on Real Data}
\label{subsec:downstream-utility}
We next examine how distribution-input samplers and sample-input user-level mechanisms compare on downstream prediction and estimation. Whereas the binary example evaluates worst-case joint TV, our real-world experiment in this section evaluates downstream losses under a fixed empirical distribution.

We use the standard UCI Adult dataset with 32,561 records ~\cite{becker1996adult}. The binary label indicates income above \$50,000. Nested subsets of three prespecified binary features---at least a bachelor's degree, age at least 40, and working more than 40 hours per week---give joint feature--label alphabets of sizes $k\in\{4,8,16\}$. Let $P_{\rm ref}$ denote the empirical joint distribution of the training records.

We compare the dependent NML and optimal independent $m$-samplers (cf.\ Theorem~\ref{thm:independent-f}), both supplied with $P_{\rm ref}$, against two user-level LDP mechanisms.  The optimal independent $m$-sampler applies the discrete single-sampler in \eqref{eq:SingleMechanism} independently at budget $\eps/m$.
The user-level mechanisms observe $n=10m$ records drawn with replacement from the training split. Coordinatewise $k$-ary randomized response privatizes the first $m$ records independently at budget $\eps/m$, while the user-level Laplace histogram uses all $n$ records, as in the binary example. All private procedures release $m$ samples under a total pure $\eps$-LDP guarantee on their respective inputs. Nonprivate i.i.d.\ sampling from $P_{\rm ref}$ provides a reference at the same release size.

Each released dataset $Y^m$ is used to construct a predictor $\widehat f(x)=[N(x,1)+1/2]/[N(x)+1]$, where $N(x,b)$ counts the released samples with feature vector $x$ and label $b\in\{0,1\}$, and $N(x)=N(x,0)+N(x,1)$. We evaluate accuracy under $P_{\rm ref}$. Excess Brier and $0$--$1$ risks are measured relative to the corresponding Bayes risks, and histogram TV is $\tv(\widehat P_{Y^m},P_{\rm ref})$. We fix $m=16$ and vary $\eps\in\{4,6,8,10,12,16\}$. We compute the expected losses exactly for NML, independent clipping, coordinatewise randomized response, and nonprivate sampling. For the Laplace histogram, we average over $300{,}000$ independent input blocks, noise draws, and synthetic releases per configuration and report pointwise $95\%$ Monte Carlo confidence intervals. 
Figure~\ref{fig:adult-fixed-m} reports the relative performance depending on the privacy budget and alphabet size for fixed $m=16$. In particular, it illustrates that dependent NML sampling can substantially improve downstream utility at sufficiently large privacy budgets. For example, at $k=16$ and $\eps=16$, the dependent NML sampler attains an excess Brier loss of $0.0382$, compared with $0.1048$ for independent clipping, $0.1260$ for coordinatewise randomized response, and $0.0798$ for the Laplace histogram. It also achieves lower excess classification risk and histogram TV error than the other private procedures at this configuration. At $k=16$ and $\eps=8$, independent clipping achieves lower error than NML on all three metrics. Appendix~\ref{app:experiment} examines varying the release size at fixed $\eps$ and $n$.

\paragraph{AI Disclosure}
The author established most of the theoretical results and wrote all proofs presented in this work. AI (GPT-Sol 5.6) assisted in developing the proof strategies for Theorems~\ref{thm:dependent-continuous-capacity} and \ref{thm:uldp-finite-input}, while the detailed arguments and final proofs were developed and written by the author. AI was also used to review all proofs and helped identify several edge cases, which were subsequently addressed by the author. In addition, AI assisted in refining the language and presentation of the manuscript, and in setting up the numerical experiments. The author takes full responsibility for the correctness of the results and the content of the manuscript.

\bibliographystyle{alpha}
\bibliography{reference}

\appendix
\section{Auxiliary Results}\label{app:auxiliary}
In this section, we list three theoretical results that are frequently used in the proofs of our main results. 

\begin{lemma}[\cite{Rukhin97-fDivBddForLRBdd}, Theorem 2.1]\label{lem:densityRatioBddToDivBdd}
Let $P,Q \in \calP(\calX)$. Suppose that $P,Q \ll \mu$ for some reference measure $\mu$ on $\calX$, and there exist $r_1,r_2 \in \mathbb{R}$ with $0 \leq r_1 < 1 < r_2$ such that the densities $p=\frac{dP}{d\mu}, q=\frac{dQ}{d\mu}$ satisfy $q(x)>0$ and $r_1 \leq \frac{p(x)}{q(x)} \leq r_2$ for $\mu$-almost every $x \in \mathcal{X}$. Then for any $f$-divergence $D_f$, we have
\begin{align}
    D_f(P\|Q) \leq \frac{1-r_1}{r_2-r_1}f(r_2) + \frac{r_2-1}{r_2-r_1}f(r_1).
\end{align}
\end{lemma}
For more recent proof of this result, see \cite[Lemma C.7]{park2024exactly} or \cite[Theorem 1]{Binette_reversePinsker}.

The following lemmas collect several useful consequences of the fact that the reference measure $H$ is non-atomic. The key observation is that a nonatomic probability measure admits measurable sets of prescribed mass that can be arranged to control their overlaps and membership patterns. This allows us to construct large families of admissible input distributions together with events whose probabilities and overlaps can be characterized explicitly. These properties play a central role in the minimax converse arguments developed throughout the paper.

\begin{lemma}\label{lem:bounded-overlap}
Let $H$ be a probability distribution on $\bbR^d$ admitting a density with respect to Lebesgue measure. For every $\tau\in(0,1)$ and every integer $T\ge1$, there exist measurable sets $A_1,\ldots,A_T\subseteq\bbR^d$ such that $H(A_i)=\tau$ for every $i\in[T]$ and
\begin{equation}\label{eq:bounded_overlap}
    \sum_{i=1}^T\mathbf1_{A_i}(x)\le \lceil T\tau\rceil,
\end{equation}
for every $x\in\bbR^d$. 
\end{lemma}

\begin{proof}
Since $H$ is absolutely continuous with respect to Lebesgue measure, its first-coordinate marginal has a continuous distribution function $F$. Consequently, the measurable map $V(x)=F(x_1)$ sends $H$ to the uniform distribution on $[0,1)$. For $i\in[T]$, define 
$$A_i\coloneqq\big\{x\in\bbR^d:\big(V(x)-(i-1)/T\big)\bmod1\in[0,\tau)\big\}.$$
Equivalently, each \(A_i\) consists of the points \(x\in\mathbb R^d\) for which \(V(x)\) belongs to the interval \([(i-1)/T,(i-1)/T+\tau)\), where intervals extending beyond \(1\) wrap around to \(0\).
Thus, each $A_i$ is the inverse image of an interval of length $\tau$. Since $V$ is uniformly distributed under $H$, we have $H(A_i)=\tau$.
Moreover, for any fixed $x$, the number of these intervals containing $V(x)$ is at most $\lceil T\tau\rceil$. This complete the proof.
\end{proof}
It is worth noting that this lemma provides an explicit and slightly stronger version of the \textit{decomposability} condition introduced in \cite[Definition~C.3]{park2024exactly}. Specifically, a probability measure $H$ is called $\tau$-decomposable if, for every $\delta>0$, there exist integers $T>u\ge1$ and measurable sets $A_1,\ldots,A_T$ such that $H(A_i)=\tau$ for all $i$, each point belongs to at most $u$ of these sets, and $\tau\le u/T<\tau+\delta$. Our lemma establishes this property with $u=\lceil T\tau\rceil$ for every sufficiently large $T$, so that $0\le u/T-\tau<1/T$. While decomposability is imposed as an assumption on the reference measure in the general formulation of \cite{park2024exactly}, it holds automatically here because $H$ admits a density with respect to Lebesgue measure and is therefore nonatomic; see also \cite[Appendix~C.4.2]{park2024exactly}. 
\begin{lemma}\label{Lem:Balanced-random-sets}
Let $H$ be a probability distribution on $\bbR^d$
admitting a density with respect to Lebesgue measure.
For every integer $N\ge1$, there exists a measurable
partition $B_1,\ldots,B_N$ of $\bbR^d$ such that
$H(B_b)=1/N$ for every $b\in[N]$.
\end{lemma}
\begin{proof}
Let $F$ be the cumulative distribution function of the
first-coordinate marginal of $H$, and define
$V(x)=F(x_1)$. Since $H$ admits a density,
$F$ is continuous, and hence $V(X)$ is uniformly
distributed on $[0,1]$ when $X\sim H$.
For $b<N$, define
$$B_b=\left\{x:V(x)\in\left[\frac{b-1}{N},\frac bN\right)\right\},$$
and let
$$B_N=\left\{x:V(x)\in\left[\frac{N-1}{N},1\right]\right\}.$$
These sets form a measurable partition of $\bbR^d$,
and $H(B_b)=1/N$ for every $b\in[N]$.
\end{proof}

The following lemmas provide a general framework for deriving minimax lower bounds from the distinguishability of input distributions. The key observation is that an $\eps$-LDP sampler cannot simultaneously assign large probabilities to many events with limited overlap, even when the corresponding target distributions concentrate on those events. By combining this privacy constraint with suitable families of distinguishable product distributions, we obtain the packing bounds needed for the discrete and continuous sampling-complexity converses.
\begin{lemma}\label{Lem:Private-incidence-bound}
    Let $Q_1,\ldots,Q_L$ be probability measures on
a measurable space $\mathcal Y$ satisfying
$Q_i(E)\le e^\eps Q_j(E)$ for every measurable
$E$ and all $i,j\in[L]$.
If measurable sets $E_1,\ldots,E_L$ satisfy
$\sum_{i=1}^L\mathbf1_{E_i}(y)\le K$ for every $y\in \calY$, then
\begin{equation}\label{eq:aux-private-incidence}
\frac1L\sum_{i=1}^LQ_i(E_i)
\le v_{L,K}\coloneqq
\frac{Ke^\eps}{L-K+Ke^\eps}.
\end{equation}
\end{lemma}

\begin{proof}
    Let $I$ be uniform on $[L]$ and, conditional on $I=i$, draw $Y\sim Q_i$. For almost every output $y$ under the marginal distribution of $Y$, define $S_y=\{i\in[L]:y\in E_i\}$ with $|S_y|\le K $. Since all $Q_i$ satisfy $Q_i(E)\leq e^\eps Q_j(E)$ for all measurable $E$, Bayes' rule implies that the posterior probabilities $\Pr(I=i\mid Y=y)$ satisfy 
\begin{equation}\label{eq:LDPPosterior}
    \Pr(I=i\mid Y=y)\leq e^\eps \Pr(I=j\mid Y=y)
\end{equation}
for all $i,j\in[L]$. Fix such an output $y$ and let $s=|S_y|\le K $. Summing \eqref{eq:LDPPosterior} over all pairs $(i,j)\in S_y\times S_y^c$ yields
\begin{equation}\label{eq:Converseproof_Posterior1}
    (L-s)\Pr(I\in S_y\mid Y=y)\leq s e^\eps (1-\Pr(I\in S_y\mid Y=y)),
\end{equation} 
Therefore, we have 
$$\Pr(I\in S_y\mid Y=y)\le\frac{se^\eps}{se^\eps+L-s}.$$
Since the right-hand side is increasing in $s$, and $s\le K$, we obtain
$$\Pr(I\in S_y\mid Y=y)\le\frac{K e^\eps}{K e^\eps+L-K }=v_{L, K}.$$
Since $Y\in E_I$ is equivalent to $I\in S_Y$, averaging over $Y$ gives
$$\frac1L\sum_{i=1}^LQ_i(E_i)=\Pr(Y\in E_I)\le v_{L, K},$$
proving the desired result \eqref{eq:aux-private-incidence}. 
\end{proof}

\begin{lemma}\label{Lem:Discrete-product-distribution-packing}
    For every $k\ge2$ and $\delta\in(0,1)$, there are $L_m=\Omega(m^{(k-1)/2})$  distributions $P_i\in\calP([k])$ and pairwise disjoint $E_i\subseteq[k]^m$ satisfying
    $$P_i^{\otimes m}(E_i)\ge1-\delta.$$
\end{lemma}
\begin{proof}
    Put $d=k-1$ and $a=1/(2kd)$.
For $\theta\in[0,a]^d$, define
$$
P_\theta(i)=\frac1k+\theta_i,\quad i\in[d],
\qquad
P_\theta(k)=\frac1k-\sum_{i=1}^d\theta_i.
$$
It can be verified that these are valid probability distributions. Choose $D>0$ with $4/D^2\le\delta$ and
consider the grid
Let $N_m\coloneqq\lfloor a\sqrt m/D\rfloor$ and consider the grid
$$\Theta_m\coloneqq\Big\{\frac D{\sqrt m}(j_1,\ldots,j_d):j_i\in\{0,\ldots,N_m\},\ i\in[d]\Big\}.$$
It contains at least
$(a/D)^d m^{d/2}$ points, and distinct
grid distributions have Euclidean distance
at least $D/\sqrt m$.

Decode $Y^m\sim P_\theta^{\otimes m}$ by
choosing the grid distribution nearest to
the empirical distribution $\widehat P_m$.
An error requires
$\|\widehat P_m-P_\theta\|_2
\ge D/(2\sqrt m)$.
Since
$$
\bbE\|\widehat P_m-P_\theta\|_2^2
=\frac{1-\sum_{i=1}^kP_\theta(i)^2}{m}
\le\frac1m,
$$
Markov's inequality therefore shows 
\begin{align*}
    \Pr\Big(\|\widehat P_m-P_\theta\|_2\ge \frac{D}{2\sqrt m}\Big) &= \Pr\Big(\|\widehat P_m-P_\theta\|^2_2\ge \frac{D^2}{4m}\Big)\\
    &\le \frac{4}{D^2}\le \delta.
\end{align*}
The disjoint decoding regions give the claim. We remark that the above construction of $P_\theta$ and the grid $\Theta_m$ are rather standard and conceptually similar to \cite[Example 5.6]{wainwright2019high}.
\end{proof}

\begin{lemma}\label{Lem:Continuous-product-distribution-packing}
    Let $H$ have density $h$ on $\bbR^d$ and fix
$0<c_1<1<c_2<\infty$. Set
$$D_*=\frac{c_2(1-c_1)\log c_2+
c_1(c_2-1)\log c_1}{c_2-c_1}.$$
For every fixed $t>0$ and all sufficiently
large $m$, there exist
$L_m=\lfloor e^{mD_*-2t\sqrt m}\rfloor$
distributions $P_i\in\calP_{c_1,c_2,h}$
and pairwise disjoint
$E_i\subseteq(\bbR^d)^m$ such that
\begin{equation}\label{eq:aux-continuous-packing}
\frac1{L_m}\sum_{i=1}^{L_m}
P_i^{\otimes m}(E_i)
\ge1-\rho_t-e^{-t\sqrt m}-\frac1{2m},
\end{equation}
where
$\rho_t=\exp(-2t^2/\log^2(c_2/c_1))$.
\end{lemma}

\begin{proof}
Set $\tau=(1-c_1)/(c_2-c_1)$,
$w=c_2\tau$, and $N=m^3$.
By Lemma~\ref{Lem:Balanced-random-sets},
there exists a measurable partition
$B_1,\ldots,B_N$ with $H(B_b)=1/N$,
constructed using $V(x)=F(x_1)$,
where $F$ is the cumulative distribution function
of the first-coordinate marginal of $H$.
For $x\in B_b$, define
$V_b(x)=NV(x)-(b-1)$.
Under $H(\cdot| B_b)$,
$V_b$ is uniformly distributed on $[0,1]$.

For each $j\in[L_m]$ and $b\in[N]$, draw
independent random variables
$U_{j,b}\sim\operatorname{Unif}[0,1)$.
Define the likelihood ratio of $P_j$
with respect to $H$, for $x\in B_b$, by
$$
\frac{dP_j}{dH}(x)=
\begin{cases}
c_2, & (V_b(x)-U_{j,b})\bmod1\in[0,\tau),\\
c_1, & \text{otherwise}.
\end{cases}
$$
Since $V_b$ is uniform under
$H(\cdot| B_b)$, the likelihood ratio
equals $c_2$ on a subset of $B_b$ of
$H$-mass $\tau/N$, regardless of the
realization of the random shifts. Consequently,
$$
P_j(B_b)
=\frac{c_2\tau+c_1(1-\tau)}{N}
=\frac1N.
$$
Thus, each $P_j$ is a probability distribution
belonging to $\calP_{c_1,c_2,h}$. Now, for each candidate $j$, define its
log-likelihood ratio
$$
S_j(y^m)=
\log\frac{dP_j^{\otimes m}}
{dH^{\otimes m}}(y^m).
$$
Under $P_j^{\otimes m}$, this is a sum of
$m$ independent random variables taking
values $\log c_2$ and $\log c_1$ with
probabilities $w$ and $1-w$, respectively.
Their mean is
$w\log c_2+(1-w)\log c_1=D_*$.
Hence, Hoeffding's inequality gives
\begin{equation}\label{eq:hoeffding1}
P_j^{\otimes m}(S_j<mD_*-t\sqrt m)
\le\rho_t.
\end{equation}
Now, consider the decoder that selects the unique
candidate whose score exceeds or equals
the threshold $a_m=mD_*-t\sqrt m$,
declaring an error if there is no unique candidate.
A decoding error can occur if the true candidate
falls below the threshold or if a false candidate
reaches it. We bound the latter probability
using the independence of the random shifts.

Let $\mathcal D$ denote the event that the
$m$ samples belong to distinct partition
cells. Since every $P_j$ assigns probability
$1/N$ to each cell, a union bound gives
$$
P_j^{\otimes m}(\mathcal D^c)
\le\frac{m(m-1)}{2N}\le\frac1{2m}.
$$
On the event $\mathcal D$, fix the true
candidate $j$, its random shifts, and the
sample vector $Y^m=y^m$.
For any false candidate $j'\ne j$, the
likelihood-ratio factors
$$
\frac{dP_{j'}}{dH}(y_1),\ldots,
\frac{dP_{j'}}{dH}(y_m),
$$
depend on distinct random shifts
$U_{j',b}$ and are therefore independent.
Each factor equals $c_2$ with probability
$\tau$ and $c_1$ otherwise. Consequently,
$$
\bbE[e^{S_{j'}(y^m)}]
=\big(\tau c_2+(1-\tau)c_1\big)^m=1,
$$
where the expectation is over the random
shifts defining the false candidate.
By Markov's inequality, the probability
that this candidate reaches the decoding
threshold is bounded by
$$
\Pr\big(S_{j'}(y^m)\ge a_m\big)
\le e^{-a_m}.
$$
This bound holds for every sample vector
in $\mathcal D$, uniformly over the true
candidate and its random shifts.
Therefore, a union bound over the $L_m-1$
false candidates yields
$$
\Pr\big(\mathcal D,\,
S_{j'}(Y^m)\ge a_m
\text{ for some }j'\ne j\big)
\le (L_m-1)e^{-a_m}
\le e^{-t\sqrt m},
$$
where the probability is taken over the
random codebook and the samples.

Combining this bound with
\eqref{eq:hoeffding1} and the probability
of $\mathcal D^c$, the average decoding
error, over the random codebook and the
uniform choice of the true candidate,
is at most $\rho_t+e^{-t\sqrt m}+\frac1{2m}.$
Hence, some deterministic realization of
the random shifts attains this bound.
Its decoding regions are pairwise disjoint,
proving \eqref{eq:aux-continuous-packing}.
\end{proof}

\section{Missing Proofs}\label{app:MissingProofs}

\subsection{Proof of Corollary~\ref{cor:independent-capacity}}\label{app:ProofCor_independent-capacity}
Note that by \eqref{eq:independent-tv-exact}, the minimax risk is at most $\alpha$ if and only if
$$\left[\frac{e^{\eps/m}}{e^{\eps/m}+k-1}\right]^m\ge1-\alpha=e^{-c_\alpha}.$$
Rearranging thus yields 
$$e^{c_\alpha/m}\ge1+(k-1)e^{-\eps/m},$$
or, equivalently, $\eps\ge m\log((k-1)/(e^{c_\alpha/m}-1))$ which proves \eqref{eq:independent-eps-exact}.

To obtain the asymptotic expansion, observe that
$$e^{c_\alpha/m}-1=\frac{c_\alpha}{m}\left(1+\frac{c_\alpha}{2m}+O_\alpha(m^{-2})\right).$$
For sufficiently large $m$, the logarithm in \eqref{eq:independent-eps-exact} is positive, so the positive part can be omitted. Using $\log(1+x)=x+O(x^2)$ as $x\to0$, we obtain
$$\log\frac{k-1}{e^{c_\alpha/m}-1}=\log m+\log\frac{k-1}{c_\alpha}-\frac{c_\alpha}{2m}+O_{k,\alpha}(m^{-2}),$$
which establishes \eqref{eq:independent-eps-asymptotic}.

We next invert the minimum privacy budget to characterize the sampling complexity. By definition,
\begin{equation}\label{eq:independent-capacity-exact}
m_\eps^{*,\mathsf{iid}}(\alpha,\calP([k]))=\max\Big\{m\in\bbN:m\Big(\log\frac{k-1}{e^{c_\alpha/m}-1}\Big)_+\le\eps\Big\}.
\end{equation}
Put $A\coloneqq(k-1)/c_\alpha$ and $G(x)\coloneqq x\log(Ax)$. Equation~\eqref{eq:independent-eps-asymptotic} shows that
\begin{equation}\label{eq:eps_m_iid}
    \eps_m^{*,\mathsf{iid}}(\alpha,\calP([k]))=G(m)-\frac{c_\alpha}{2}+O_{k,\alpha}(m^{-1}).
\end{equation}
Thus, the minimum privacy budget differs from $G(m)$ by a bounded term as $m\to\infty$. 
To approximate the sampling complexity, let $x_\eps$ denote the unique positive solution of $\eps=G(x)$. This equation can be solved explicitly using the Lambert $W$ function. Indeed, setting $z=\log(Ax_\eps)$ gives $ze^z=A\eps$, thus $z=W(A\eps)$ leading to 
$$x_\eps=\frac{\eps}{W(A\eps)}.$$
To relate this real-valued solution to the integer sampling complexity, note that \eqref{eq:eps_m_iid} implies that there exist constants $C>0$ and $M$ such that the difference between the minimum privacy budget and $G(m)$ is at most $C$ for all $m\ge M$. Since $G$ is increasing and the correction term is negative for sufficiently large $m$, we have $\eps_{\lfloor x_\eps\rfloor}^{*,\mathsf{iid}}(\alpha,\calP([k]))\le G(\lfloor x_\eps\rfloor)\le\eps$. Thus, $\lfloor x_\eps\rfloor$ is feasible for all sufficiently large $\eps$.

Conversely, since $G''(x)=1/x>0$, for every integer $m\ge\lceil x_\eps\rceil+1$, convexity gives
$$G(m)\ge G(x_\eps)+(m-x_\eps)G'(x_\eps)\ge\eps+G'(x_\eps).$$
Moreover, $G'(x_\eps)=W(A\eps)+1\to\infty$ as $\eps\to\infty$. Hence, for sufficiently large $\eps$, we have $G'(x_\eps)>C$. This, together with the above inequality, implies 
$$\eps_m^{*,\mathsf{iid}}(\alpha,\calP([k]))\ge G(m)-C>\eps + G'(x_\eps)-C>\eps.$$ Therefore, no integer $m\ge\lceil x_\eps\rceil+1$ is feasible, and consequently
$$\lfloor x_\eps\rfloor\le m_\eps^{*,\mathsf{iid}}(\alpha,\calP([k]))\le\lceil x_\eps\rceil.$$
It follows that $m_\eps^{*,\mathsf{iid}}(\alpha,\calP([k]))=x_\eps+O(1)$, establishing \eqref{eq:independent-capacity-asymptotic}.

\subsection{Proof of Proposition~\ref{prop:continuous-positive-capacity}}\label{app:ProofProp_continuous-positive-capacity}
Let $\Psi_m(\eta)\coloneqq\calR_m^{\mathsf{iid}}(m\eta,\calP_{c_1,c_2,h})$, which is given by \eqref{eq:independent-continuous-tv} for $0\le\eta<\eta_0$ and is zero for $\eta\ge\eta_0$. Then, we have  
\begin{equation}\label{eq:continuous-positive-inverse}
\begin{aligned}
\eps_m^{*,\mathsf{iid}}(\alpha,\calP_{c_1,c_2,h})&=m\inf\{\eta\ge0:\Psi_m(\eta)\le\alpha\},\\
m_\eps^{*,\mathsf{iid}}(\alpha,\calP_{c_1,c_2,h})&=\max\{m\in\bbN:\Psi_m(\eps/m)\le\alpha\}.
\end{aligned}
\end{equation}
For brevity, let $A\coloneqq c_2\tau$ and $B\coloneqq c_1(1-\tau)$, so that $A+B=1$ and $\beta_\alpha=2\Phi^{-1}((1+\alpha)/2)/\sqrt{AB}$.

To characterize the transition near $\eta_0$, fix an arbitrary $z>0$, representing the scaled distance from the critical privacy threshold, and let $\eta_m\coloneqq\eta_0-z/\sqrt m$ for sufficiently large $m$.  Taylor expansion of \eqref{eq:continuous-parameters} at $\eta_0$ shows that $r_1$ and $r_2$ evaluated at $\eta_m$ satisfy 
\begin{align*}
    r_1&=1-\frac{Az}{\sqrt m}+O(m^{-1}),\\ r_2&=1+\frac{Bz}{\sqrt m}+O(m^{-1}),\\ u_{\eta_m}&=A+O(m^{-1/2}).
\end{align*}
Let $L_{m,1},\ldots,L_{m,m}$ be independent random variables taking values $r_2$ (evaluated at $\eta_m$) with probability $u_{\eta_m}$ and $r_1$ (evaluated at $\eta_m$) otherwise. 
Since $A+B=1$ and $\mathbb E[L_{m,i}]=1$, the previous expansions imply
$$\mathbb E[(L_{m,i}-1)^2]=\frac{ABz^2}{m}+O(m^{-3/2}),\qquad |L_{m,i}-1|=O(m^{-1/2}).$$
Using the Taylor expansion $\log(1+t)=t-t^2/2+O(t^3)$ and $\mathbb E[L_{m,i}-1]=0$, we obtain
$$m\mathbb E[\log L_{m,i}]=-\frac{ABz^2}{2}+o(1),\qquad m\operatorname{Var}(\log L_{m,i})=ABz^2+o(1).$$
Moreover, $\log L_{m,i}=O(m^{-1/2})$ uniformly over its two possible values, so the Lindeberg condition is satisfied. Thus, we can apply the triangular-array central limit theorem \cite[Theorem 27.2]{billingsley1995probability} giving
$$S_m\coloneqq\sum_{i=1}^m\log L_{m,i}\xrightarrow{d}Z,\qquad Z\sim\mathcal N(-ABz^2/2,ABz^2).$$
By the continuous mapping theorem, $e^{S_m}$ converges in distribution to $e^Z$. Furthermore, independence and the preceding second-moment estimate yield
$$\mathbb E[e^{2S_m}]=\big(\mathbb E[L_{m,1}^2]\big)^m=\Big(1+\frac{ABz^2}{m}+O(m^{-3/2})\Big)^m\longrightarrow e^{ABz^2}<\infty.$$
Hence $\{e^{S_m}\}_{m\ge1}$ is uniformly integrable. Since $(x-1)_+\le x$ for $x\ge0$, uniform integrability and convergence in distribution imply
$$\Psi_m(\eta_m)=\mathbb E[(e^{S_m}-1)_+]\longrightarrow\mathbb E[(e^Z-1)_+]=2\Phi\Big(\frac{z\sqrt{AB}}2\Big)-1.$$
The same limit holds for $z=0$, since $\Psi_m(\eta_0)=0$.

The limiting function $F(z)\coloneqq2\Phi(z\sqrt{AB}/2)-1$ is continuous and strictly increasing on $[0,\infty)$, with $F(\beta_\alpha)=\alpha$. Consequently, for any fixed $\delta\in(0,\beta_\alpha)$ and all sufficiently large $m$,
$$\Psi_m\left(\eta_0-\frac{\beta_\alpha-\delta}{\sqrt m}\right)<\alpha<\Psi_m\left(\eta_0-\frac{\beta_\alpha+\delta}{\sqrt m}\right).$$
Since $\Psi_m(\eta)$ is nonincreasing in $\eta$, the minimum privacy budget must satisfy
$$m\eta_0-(\beta_\alpha+\delta)\sqrt m<\eps_m^{*,\mathsf{iid}}(\alpha,\calP_{c_1,c_2,h})\le m\eta_0-(\beta_\alpha-\delta)\sqrt m.$$
Letting $\delta\downarrow0$ establishes \eqref{eq:continuous-positive-eps-asymptotic}.

It remains to invert this expansion to obtain the sampling complexity. Write $B_m\coloneqq\eps_m^{*,\mathsf{iid}}(\alpha,\calP_{c_1,c_2,h})$. The sequence $\{B_m\}$ is nondecreasing: any feasible independent $(m+1)$-sampler induces, by discarding one output coordinate, an independent $m$-sampler with no larger privacy budget or TV error.
For any fixed $\delta>0$, define the integers
$$m_\pm(\eps)\coloneqq\Big\lfloor\frac{\eps}{\eta_0}+\Big(\frac{\beta_\alpha}{\eta_0^{3/2}}\pm\delta\Big)\sqrt\eps\Big\rfloor.$$
Since $m_\pm(\eps)=\eps/\eta_0+O(\sqrt\eps)$, we have $\sqrt{m_\pm(\eps)}=\sqrt{\eps/\eta_0}+O(1)$. Substituting this into \eqref{eq:continuous-positive-eps-asymptotic} gives
$$B_{m_\pm(\eps)}=\eps\pm\eta_0\delta\sqrt\eps+o(\sqrt\eps).$$
Thus, for all sufficiently large $\eps$, $m_-(\eps)$ is feasible whereas $m_+(\eps)$ is not. By monotonicity of $\{B_m\}$,
$$m_-(\eps)\le m_\eps^{*,\mathsf{iid}}(\alpha,\calP_{c_1,c_2,h})<m_+(\eps).$$
Since $\delta>0$ is arbitrary, this establishes \eqref{eq:continuous-positive-capacity-asymptotic}.

\subsection{Optimal domination constant for $\calP_{c_1,c_2,h}$}\label{app:optimality}
We show that
$$\inf_{Q\in\calP((\bbR^d)^m)}\inf\{C>0:P^{\otimes m}\le CQ,\ \forall P\in\calP_{c_1,c_2,h}\}=c_2^m.$$
The upper bound follows immediately by taking $Q=H^{\otimes m}$, since $p\le c_2h$ for every $P\in\calP_{c_1,c_2,h}$.

For the lower bound, suppose that $Q$ is a probability distribution on $(\bbR^d)^m$ satisfying $P^{\otimes m}\le CQ$ for every $P\in\calP_{c_1,c_2,h}$. Choose an integer $N\ge m/\tau$, where $\tau=(1-c_1)/(c_2-c_1)$. By Lemma~\ref{Lem:Balanced-random-sets}, there exists a measurable partition $B_1,\ldots,B_N$ of $\bbR^d$ such that $H(B_i)=1/N$ for every $i\in[N]$. For each $(i_1,\ldots,i_m)\in[N]^m$, we have $H(\bigcup_{j=1}^m B_{i_j})\le m/N\le\tau$. Since $H$ is non-atomic, there exists a measurable set $A$ containing $\bigcup_{j=1}^m B_{i_j}$ with $H(A)=\tau$. The distribution $P_A$ with density $p_A=c_2h\mathbf{1}_A+c_1h\mathbf{1}_{A^c}$ belongs to $\calP_{c_1,c_2,h}$ and satisfies
$$CQ(B_{i_1}\times\cdots\times B_{i_m})\ge P_A^{\otimes m}(B_{i_1}\times\cdots\times B_{i_m})=\frac{c_2^m}{N^m}.$$
Summing over all $(i_1,\ldots,i_m)\in[N]^m$ yields $C\ge c_2^m$, as desired.

\subsection{Proof of Theorem~\ref{thm:dependent-continuous-positive-exact}}\label{app:ProofThm_dependent-continuous-positive-exact}
Write $t=e^\eps$, $\mu=H^{\otimes m}$, $R_P=P^{\otimes m}$, and $L_P=dR_P/d\mu$. Define $A(b)=\bbE[(b-Z_m)_+]$ and $B(b)=\bbE[(Z_m-tb)_+]$. By continuity, $\max\{A(b),B(b)\}$ admits a minimizer over $[t^{-1},1]$.

We first prove the achievability. To do so, fix any minimizing $b$. We first show that there exists $r_P>0$ such that the density $q_P=\operatorname{clip}(L_P/r_P;b,tb)$ integrates to one. Define
$$F_P(r)\coloneqq\int\operatorname{clip}(L_P/r;b,tb)\,d\mu.$$
Note that $F_P$ is continuous by dominated convergence and nonincreasing in $r$. Moreover, since $L_P\le c_2^m$, we have $F_P(r)=b\le1$ for all sufficiently large $r$. In particular, if $b=1$, the normalization is immediate.

If $c_1>0$, then $L_P\ge c_1^m$ $\mu$-almost surely, and hence $F_P(r)=tb\ge1$ for all sufficiently small $r>0$. Thus, the existence of $r_P$ follows from continuity.

If $c_1=0$, then $Z_m$ takes values $0$ and $c_2^m$ with probabilities $1-c_2^{-m}$ and $c_2^{-m}$, respectively. Consequently,
$$A(b)=b(1-c_2^{-m}),\qquad B(b)=(1-tbc_2^{-m})_+.$$
Since $A(b)$ is strictly increasing and $B(b)$ is strictly decreasing wherever it is positive, their maximum is uniquely minimized at their intersection, yielding $b=c_2^m/(t+c_2^m-1)\in[t^{-1},1]$. Since $L_P\le c_2^m$ and $\int L_Pd\mu=1$, we have $\mu(L_P>0)\ge c_2^{-m}$. 
Therefore,
$$\lim_{r\downarrow0}F_P(r)=b+(t-1)b\mu(L_P>0)\ge b+(t-1)bc_2^{-m}=1.$$
If the inequality is strict, the existence of $r_P$ follows from continuity. If equality holds and $t>1$, then $\mu(L_P>0)=c_2^{-m}$, which implies that $L_P=c_2^m$ $\mu$-almost surely on $\{L_P>0\}$. In this case, $F_P(r)=1$ for all sufficiently small $r>0$. If $t=1$, then $b=1$ and $F_P(r)=1$ for every $r>0$. Thus, in all cases, there exists $r_P>0$ such that $F_P(r_P)=1$.

We now show that the resulting distribution $Q_P$ with density $q_P$ relative to $\mu$ is a TV projection of $R_P$ onto the set of probability distributions whose densities take values in $[b,tb]$. Any such density must add at least $\int(b-L_P)_+\,d\mu$ and remove at least $\int(L_P-tb)_+\,d\mu$ relative to $L_P$. The larger of these two quantities is therefore a lower bound on the TV distance. The clipping construction attains this bound. Indeed, if $r_P\ge1$, then $(q_P-L_P)_+=(b-L_P)_+$, whereas if $r_P\le1$, then $(L_P-q_P)_+=(L_P-tb)_+$. Since $q_P$ and $L_P$ both integrate to one, in either case we have
$$\tv(R_P,Q_P)=\max\Big\{\int(b-L_P)_+\,d\mu,\,\int(L_P-tb)_+\,d\mu\Big\}.$$
All output densities belong to the same band $[b,tb]$, and thus the sampler is $\eps$-LDP.

We bound this TV error by the same argument used in the achievability proof of Theorem~\ref{thm:independent-continuous-f}. Applying Lemma~\ref{lem:densityRatioBddToDivBdd} to $(P,H)$ with likelihood-ratio bounds $c_1,c_2$, and normalizing a convex function $\varphi$ by subtracting $\varphi(1)$, gives $\bbE_H[\varphi(dP/dH)]\le(1-\tau)\varphi(c_1)+\tau\varphi(c_2)$. Applying this bound successively to the independent factors of $L_P$, as in that proof, yields
$$\bbE_\mu[\varphi(L_P)]\le\bbE[\varphi(Z_m)].$$
Taking $\varphi(z)=(b-z)_+$ and $\varphi(z)=(z-tb)_+$ gives
$$\tv(R_P,Q_P)\le\max\{A(b),B(b)\}.$$
Since $b$ is a minimizer, taking the supremum over $P\in\calP_{c_1,c_2,h}$ proves achievability.

For completeness, the sampler can be chosen to be measurable in $P$. Equipping the input class with the evaluation $\sigma$-field, a jointly measurable version of $dP/dH$ can be obtained by taking the limit of the cellwise ratios $P(C)/H(C)$ over a refining sequence of finite Borel partitions generating the Borel $\sigma$-field, assigning the value one on null cells and wherever the limit does not exist. By martingale convergence, this is a version of $dP/dH$ for every $P$. Consequently, $F_P(r)$ is jointly measurable in $(P,r)$. For $b<1$, we may choose
$$r_P=\sup\{r>0,\ F_P(r)\ge1\}.$$
By the preceding existence argument and the continuity and monotonicity of $F_P$, this choice is finite, strictly positive, measurable in $P$, and satisfies $F_P(r_P)=1$. For $b=1$, we may simply take $r_P=c_2^m$. Thus, the clipping sampler defines a probability kernel.

Now, we prove the converse. To this end, fix an $\eps$-LDP $m$-sampler $\sM^{(m)}$ and let $r$ be its worst-case TV risk. We first construct a finite family of admissible inputs. By Lemma~\ref{Lem:Balanced-random-sets}, partition the space into cells $C_1,\ldots,C_N$ of $H$-mass $1/N$. For sufficiently large $N\ge m$, set $s_N=\lfloor N\tau\rfloor$, $\tau_N=s_N/N$, and $a_N=(1-c_2\tau_N)/(1-\tau_N)$. For every $S\subseteq[N]$ with $|S|=s_N$, define
$$\frac{dP_S}{dH}=c_2\mathbf1_{A_S}+a_N\mathbf1_{A_S^c},\qquad A_S=\bigcup_{i\in S}C_i.$$
Since $c_2\tau_N+a_N(1-\tau_N)=1$ and $\tau_N\le\tau$, we have $c_1\le a_N\le1$, so $P_S\in\calP_{c_1,c_2,h}$. Write $R_S=P_S^{\otimes m}$, $L_S=dR_S/d\mu$, and $Q_S=\sM^{(m)}_{P_S}$.

We may replace the finitely many $Q_S$ by output distributions having densities relative to $\mu$. Indeed, choose a common $\mu$-null set $D$ carrying all their singular parts. Apply the same post-processing to every output distribution, replacing an output in $D$ by an independent draw from $\mu$ and leaving other outputs unchanged. This fixes every $R_S$, preserves privacy, and cannot increase TV by data processing. Denote the new distributions by $\widetilde Q_S=q_S\mu$. Thus, $\tv(R_S,\widetilde Q_S)\le r$.

The privacy constraint implies that $q_S\le tq_T$ for every $S,T$, outside a common $\mu$-null set. Consequently, the function $g=\min_Tq_T$ satisfies $g\le q_S\le tg$ for every $S$. Integrating gives $t^{-1}\le b\coloneqq\int g\,d\mu\le1$. The two expressions for TV now yield
$$r\ge\int(q_S-L_S)_+\,d\mu\ge\int(g-L_S)_+\,d\mu,\qquad r\ge\int(L_S-q_S)_+\,d\mu\ge\int(L_S-tg)_+\,d\mu.$$
Average these inequalities over a uniformly chosen $S$. The function $g$ is fixed in this averaging, since it was defined from the whole family. Let $\calD_N$ be the set of tuples whose coordinates lie in distinct cells. Since the cell indices under $\mu=H^{\otimes m}$ are independent and uniform,
$$\mu(\calD_N^c)=1-\frac{(N)_m}{N^m}\le d_N\coloneqq\frac{\binom m2}{N}.$$
At any fixed tuple in $\calD_N$, the membership indicators $\mathbf1_{A_S}(y_1),\ldots,\mathbf1_{A_S}(y_m)$ have the law of $m$ draws without replacement from $N$ labels, of which $s_N$ are one. Couple these draws to draws with replacement. They agree whenever the latter draws use distinct labels, so their probability of disagreement is at most $d_N$.

The draws with replacement give independent Bernoulli$(\tau_N)$ indicators. Let $Z_{m,N}$ be the corresponding product of $m$ factors taking values $c_2,a_N$. On $\calD_N$, the coupling changes either positive-part expectation by at most $c_2^md_N$, because the positive part is $1$-Lipschitz in the product. On $\calD_N^c$, the change is at most $c_2^m$, and this set has $\mu$-mass at most $d_N$. Fubini's theorem therefore gives
$$r+\Delta_N\ge\max\Big\{\int\bbE[(g(y)-Z_{m,N})_+]\,d\mu(y),\,\int\bbE[(Z_{m,N}-tg(y))_+]\,d\mu(y)\Big\},\qquad \Delta_N=2c_2^md_N.$$
Here the expectation is over $Z_{m,N}$, whose law is independent of $y$. Both integrands are convex functions of $g(y)$. Jensen's inequality and $\int g\,d\mu=b$ imply
$$r+\Delta_N\ge\max\big\{\bbE[(b-Z_{m,N})_+],\,\bbE[(Z_{m,N}-tb)_+]\big\}.$$

Finally, $\tau_N\to\tau$ and $a_N\to c_1$. Using common independent uniform random variables to generate the factors couples $Z_{m,N}$ and $Z_m$ so that $Z_{m,N}\to Z_m$ almost surely. All products are bounded by $c_2^m$, so $\delta_N\coloneqq\bbE|Z_{m,N}-Z_m|\to0$ by bounded convergence. The $1$-Lipschitz property makes the resulting error bound uniform in $b$. Since $b\in[t^{-1},1]$, we conclude that
$$r\ge\min_{t^{-1}\le v\le1}\max\big\{\bbE[(v-Z_m)_+],\,\bbE[(Z_m-tv)_+]\big\}-\Delta_N-\delta_N.$$
Letting $N\to\infty$ proves the lower bound for every $\eps$-LDP $m$-sampler.
\subsection{Proof of Proposition~\ref{prop:dependent-f-projection}}\label{app:Proof_dependent-f-projection}
Let $t=e^\eps$ and fix any $Q\in\calQ_b$ with density $q=dQ/d\mu$. For any $a\ge r_P$, the definition of $q_P$ gives
$$\int(L_P-aq_P)_+d\mu=\int(L_P-atb)_+d\mu\le\int(L_P-aq)_+d\mu.$$
Similarly, for any $0\le a\le r_P$, we have
$$\int(aq_P-L_P)_+d\mu=\int(ab-L_P)_+d\mu\le\int(aq-L_P)_+d\mu.$$
Since $L_P$, $q_P$, and $q$ all integrate to one, the latter inequality also implies $\int(L_P-aq_P)_+d\mu\le\int(L_P-aq)_+d\mu$. Consequently, for every $a\ge0$,
$$\bbE_{\sM_P^{(m)}}\Big[\Big(\frac{dP^{\otimes m}}{d\sM_P^{(m)}}-a\Big)_+\Big]\le\bbE_Q\Big[\Big(\frac{dP^{\otimes m}}{dQ}-a\Big)_+\Big].$$
Since both likelihood ratios have mean one, the positive-part characterization of convex order \cite[Theorem~3.A.1(a)]{shaked2007stochastic} implies that
$$\bbE_{\sM_P^{(m)}}\Big[f\Big(\frac{dP^{\otimes m}}{d\sM_P^{(m)}}\Big)\Big]\le\bbE_Q\Big[f\Big(\frac{dP^{\otimes m}}{dQ}\Big)\Big]$$
for every convex function $f$ with $f(1)=0$. Equivalently, $D_f(P^{\otimes m}\|\sM_P^{(m)})\le D_f(P^{\otimes m}\|Q)$. Since $Q\in\calQ_b$ was arbitrary and $\sM_P^{(m)}\in\calQ_b$, the desired result follows.
\subsection{Proof of Theorem~\ref{thm:dependent-continuous-zero-exact}}\label{app:ProofThm_ependent-continuous-zero-exact}
As shown in the proof of Theorem~\ref{thm:dependent-continuous-positive-exact}, when $c_1=0$, the optimal value of $b$ is $c_2^m/(e^\eps+c_2^m-1)$. 

\emph{Achievability.}
Let $\mu=H^{\otimes m}$, $t=e^\eps$, and $L_P=dP^{\otimes m}/d\mu$. The output density of the common-reference sampler relative to $\mu$ is
$$q_P^H=b+\frac{(t-1)b}{c_2^m}L_P.$$
Since $0\le L_P\le c_2^m$, we have $b\le q_P^H\le tb$, implying that the sampler is $\eps$-LDP. Moreover,
$$\sM_P^{(m),H}\ge\left(\zeta_{m,\eps}+\frac{1-\zeta_{m,\eps}}{c_2^m}\right)P^{\otimes m}=s_{m,\eps}P^{\otimes m}.$$
Consequently, Lemma~\ref{lem:densityRatioBddToDivBdd} gives
$$D_f(P^{\otimes m}\|\sM_P^{(m),H})\le s_{m,\eps}f(s_{m,\eps}^{-1})+(1-s_{m,\eps})f(0).$$
Also note that since $b\le q_P^H\le tb$, the output distribution of the common-reference sampler belongs to $\calQ_b$ defined in \eqref{eq:Q_b}. Thus, Proposition~\ref{prop:dependent-f-projection} implies
$$D_f(P^{\otimes m}\|\sM_P^{(m)})\le D_f(P^{\otimes m}\|\sM_P^{(m),H})$$
for every $P\in\calP_{0,c_2,h}$ and every $f$-divergence, where $\sM^{(m)}$ denotes the clipping sampler. This establishes the pointwise comparison and completes the achievability proof.

\emph{Converse.}
For the converse, fix $m$ and $\eps$, and let $\sM^{(m)}$ be an arbitrary $\eps$-LDP $m$-sampler. We construct a finite collection of admissible input distributions whose products are nearly concentrated on sets with controlled overlap.

For each sufficiently large integer $N$, let $s_N\coloneqq\lceil N/c_2\rceil$ and let $\mathscr S_N$ denote the collection of all subsets $S\subseteq[N]$ of cardinality $s_N$. By Lemma~\ref{Lem:Balanced-random-sets} , there exists a measurable partition $B_1,\ldots,B_N$ of $\bbR^d$ satisfying $H(B_i)=1/N$ for every $i\in[N]$. For each $S\in\mathscr S_N$, define $A_S=\bigcup_{i\in S}B_i$ and
$$P_S(dx)\coloneqq H(dx|A_S)=\frac1{H(A_S)}\mathbf1_{A_S}(x)H(dx).$$
We have $H(A_S)=s_N/N$ and $dP_S/dH=(N/s_N)\mathbf1_{A_S}$. Since $s_N\ge N/c_2$, it follows that $dP_S/dH\le c_2$ and $P_S\in\calP_{0,c_2,h}$.

For each $S\in\mathscr S_N$, let $E_S\subseteq(\bbR^d)^m$ be the set of vectors whose coordinates belong to $m$ distinct partition cells, all indexed by $S$, that is, 
$$E_S=\bigcup_{\substack{i_1,\ldots,i_m\in S\\i_a\ne i_b\text{ for }a\ne b}}
B_{i_1}\times\cdots\times B_{i_m}.$$
Under $P_S$ the partition-cell index is uniform on $S$, i.e., for $i\in S$, we have $P_S(B_i)=H(B_i)/H(A_S)=\frac1{s_N}.$ Thus, $m$ independent draws have distinct cell indices with probability 
\begin{equation}\label{eq:dependent-continuous-zero-packing}
P_S^{\otimes m}(E_S)=\frac{(s_N)_m}{s_N^m}\to 1,
\end{equation}
as $N\to \infty$, where $(n)_m=n(n-1)\cdots(n-m+1)$.
For any $y^m$ whose coordinates belong to $m$ distinct partition cells exactly
$\binom{N-m}{s_N-m}$ subsets $S$ of size $s_N$ contain
all these indices. Therefore,
$$\sum_{S\in\mathscr S_N}\mathbf1_{E_S}(y^m)\le\binom{N-m}{s_N-m}.$$
If two coordinates belong to the same cell, the left-hand side is zero.
We can therefore apply Lemma~\ref{Lem:Private-incidence-bound} to the family of output distributions $\{\sM^{(m)}_{P_S}:S\in\mathscr S_N\}$ and events $\{E_S:S\in\mathscr S_N\}$, with $L=\binom{N}{s_N}$ and $K=\binom{N-m}{s_N-m}$. Since $\sM^{(m)}$ is $\eps$-LDP, the lemma gives
\begin{equation}\label{eq:dependent-continuous-zero-posterior}
\frac1{|\mathscr S_N|}\sum_{S\in\mathscr S_N}\sM^{(m)}_{P_S}(E_S)\le \frac{K e^\eps}{L+(e^\eps-1)K}\eqqcolon v_N.
\end{equation}
The average bound gives a subset $\widehat S_N$ with $\sM^{(m)}_{P_{\widehat S_N}}(E_{\widehat S_N})\le v_N$. Since $K/L=(s_N)_m/(N)_m\to c_2^{-m}$, we have $v_N\to s_{m,\eps}<1$.
Hence, $p_N\coloneqq P_{\widehat S_N}^{\otimes m}(E_{\widehat S_N})=(s_N)_m/s_N^m$ exceeds $v_N$ for sufficiently large $N$. Applying the data processing inequality for the deterministic function under $y^m\mapsto\mathbf1_{E_{\widehat S_N}}(y^m)$ gives
\begin{align*}
\sup_{P\in\calP_{0,c_2,h}}D_f(P^{\otimes m}\|\sM^{(m)}_P)
&\ge D_f\big(\operatorname{Ber}(p_N)\big\|\operatorname{Ber}(\sM^{(m)}_{P_{\widehat S_N}}(E_{\widehat S_N}))\big)\\
&\ge D_f\big(\operatorname{Ber}(p_N)\big\|\operatorname{Ber}(v_N)\big),
\end{align*}
where the last inequality is due to the monotonicity of $t\mapsto D_f(\operatorname{Ber}(p)\|\operatorname{Ber}(t))$ for $t\in [0, p]$; see the footnote in the proof of Theorem~\ref{thm:independent-continuous-f}.
Finally, since $s_N/N\to1/c_2$, we have $v_N\to s_{m,\eps}$. Together with \eqref{eq:dependent-continuous-zero-packing} and the lower semicontinuity of $f$-divergences, letting $N\to\infty$ gives
\begin{align*}
\sup_{P\in\calP_{0,c_2,h}}D_f(P^{\otimes m}\|\sM^{(m)}_P)
&\ge D_f(\operatorname{Ber}(1)\|\operatorname{Ber}(s_{m,\eps}))\\
&=s_{m,\eps}f(s_{m,\eps}^{-1})+(1-s_{m,\eps})f(0).
\end{align*}
Since $\sM^{(m)}$ was arbitrary, this proves the matching minimax lower bound and hence \eqref{eq:dependent-continuous-zero-f}.

\subsection{Proof of Theorem~\ref{thm:dependent-continuous-capacity}}\label{app:ProofThm_dependent-continuous-capacity}
Set $S_m=\log Z_m$ and define the tilted distribution $P_*$ by $dP_*=Z_m\,dP$. The factors in $Z_m$ are independent and have mean one, so the tilt acts independently on each factor and changes its probability of taking the value $c_2$ from $\tau$ to $w=c_2\tau$. Thus, under $P_*$, $S_m$ is a sum of $m$ i.i.d.\ terms with mean $D_*$ and variance $V_*$ per term.

For any real $a$, we have
$$\bbE[(Z_m-e^a)_+]=P_*(S_m>a)-\bbE_*[e^{a-S_m}\mathbf1_{\{S_m>a\}}].$$
By the Berry--Esseen theorem, $P_*(u<S_m\le u+1)=O(m^{-1/2})$ uniformly in $u\in\bbR$. Consequently,
$$\bbE_*[e^{a-S_m}\mathbf1_{\{S_m>a\}}]\le\sum_{j=0}^\infty e^{-j}P_*(a+j<S_m\le a+j+1)=O(m^{-1/2}),$$
uniformly in $a$. Applying the Berry--Esseen theorem again gives
$$\bbE[(Z_m-e^a)_+]=1-\Phi\left(\frac{a-mD_*}{\sqrt{mV_*}}\right)+O(m^{-1/2}),$$
uniformly in $a\in\bbR$.

Now take $\eps=mD_*+z\sqrt m$ and choose $b=1-\Phi(z/\sqrt{V_*})$, which is feasible for sufficiently large $m$. By the preceding bound with $a=\eps+\log b$,
$$B(b)=\bbE[(Z_m-e^\eps b)_+]=b+O(m^{-1/2}),$$
where the remainder is uniform over compact sets of $z$. On the other hand, letting $\kappa=(1-\tau)\sqrt{c_1}+\tau\sqrt{c_2}<1$, we have
$$0\le b-A(b)=\bbE[\min\{b,Z_m\}]\le\bbE[\sqrt{Z_m}]=\kappa^m.$$
By Proposition~\ref{prop:dependent-continuous-risk-bounds}, we have
$$\left|\calR_m(\eps,\calP_{c_1,c_2,h})-b\right|\le\max\{|A(b)-b|,|B(b)-b|\}=O(m^{-1/2}).$$
Recalling that $b=1-\Phi(z/\sqrt{V_*})$ establishes \eqref{eq:dependent-continuous-gaussian}.

To prove \eqref{eq:dependent-continuous-positive-eps}, let $q_\alpha=\sqrt{V_*}\,\Phi^{-1}(1-\alpha)$. Since the derivative of $z\mapsto1-\Phi(z/\sqrt{V_*})$ is strictly negative at $q_\alpha$ and the remainder in \eqref{eq:dependent-continuous-gaussian} is uniform in a neighborhood of $q_\alpha$, for a sufficiently large constant $K>0$, the risk at $z=q_\alpha-K/\sqrt m$ is strictly above $\alpha$, while the risk at $z=q_\alpha+K/\sqrt m$ is strictly below $\alpha$, for all sufficiently large $m$. By monotonicity of the risk in $\eps$, it follows that $\eps_m^*(\alpha,\calP_{c_1,c_2,h})=mD_*+q_\alpha\sqrt m+O(1)$, establishing \eqref{eq:dependent-continuous-positive-eps}.

To invert this expansion, set $m_\pm=\lfloor\eps/D_*-q_\alpha\sqrt\eps/D_*^{3/2}\pm K\rfloor$. By \eqref{eq:dependent-continuous-positive-eps}, for a sufficiently large fixed $K$, $m_-$ is feasible and $m_+$ is infeasible for all sufficiently large $\eps$. Since discarding a released sample cannot increase TV, the minimax risk is nondecreasing in $m$. It follows that $m_-\le m_\eps^*(\alpha,\calP_{c_1,c_2,h})<m_+$, which establishes \eqref{eq:dependent-continuous-positive-capacity}.

\subsection{Proof of Theorem~\ref{thm:uldp-finite-input}}\label{app:ProofThm_uldp-finite-input} 
For every user-level $\eps$-LDP mechanism $W$, averaging \eqref{eq:UserLevel_LDP} over $P^{\otimes n}\otimes{P'}^{\otimes n}$ gives $Q_{P,W}^{(m)}(A)\le e^\eps Q_{P',W}^{(m)}(A)$. Thus, $P\mapsto Q_{P,W}^{(m)}$ is an admissible private $m$-sampler. Taking the supremum over $P$ and then the infimum over $W$ yields $\calR_m(\eps,\calP([k]))\le\calR_{n,m}^{\mathsf{ULDP}}(\eps,\calP([k]))$.

For the upper bound, fix $\xi>0$ and choose an $\eps$-LDP $m$-sampler $\sM^{(m)}$ with worst-case TV risk at most $\calR_m(\eps,\calP([k]))+\xi$. Given $x^n$, let $\widehat P_{x^n}$ be its empirical distribution and define $W(\cdot|x^n)=\sM^{(m)}_{\widehat P_{x^n}}$. Since every empirical distribution belongs to $\calP([k])$, the privacy guarantee of $\sM^{(m)}$ applies to the empirical distributions of any two input blocks. Hence $W$ satisfies \eqref{eq:UserLevel_LDP}.

For $X^n\sim P^{\otimes n}$, the output distribution of $W$ is $Q_{P,W}^{(m)}=\mathbb E[\sM^{(m)}_{\widehat P_{X^n}}]$. Introduce the intermediate distribution $\overline Q_P^{(m)}=\mathbb E[\widehat P_{X^n}^{\otimes m}]$, obtained by drawing $m$ samples with replacement from the same input block. By convexity of TV and the worst-case risk guarantee of $\sM^{(m)}$,
$$\tv(Q_{P,W}^{(m)},\overline Q_P^{(m)})\le\mathbb E\big[\tv(\sM^{(m)}_{\widehat P_{X^n}},\widehat P_{X^n}^{\otimes m})\big]\le\calR_m(\eps,\calP([k]))+\xi.$$
To compare $\overline Q_P^{(m)}$ with $P^{\otimes m}$, draw $I_1,\ldots,I_m$ independently and uniformly from $[n]$, independently of $X^n$. Then $(X_{I_1},\ldots,X_{I_m})$ has law $\overline Q_P^{(m)}$. Conditional on the indices being distinct, the selected observations have joint distribution $P^{\otimes m}$, since each fixed tuple of distinct indices selects independent observations. The probability of distinct indices is $(n)_m/n^m$. Thus $\overline Q_P^{(m)}$ has a mixture component equal to $P^{\otimes m}$ with weight $(n)_m/n^m$, and $\tv(\overline Q_P^{(m)},P^{\otimes m})\le 1-(n)_m/n^m$.

Combining the two bounds by the triangle inequality, for every $P\in\calP([k])$ we have
$$\tv(Q_{P,W}^{(m)},P^{\otimes m})\le\tv(Q_{P,W}^{(m)},\overline Q_P^{(m)})+\tv(\overline Q_P^{(m)},P^{\otimes m})\le\calR_m(\eps,\calP([k]))+\xi+1-\frac{(n)_m}{n^m}.$$
Since $W$ is user-level $\eps$-LDP, its worst-case risk $\sup_{P\in\calP([k])}\tv(Q_{P,W}^{(m)},P^{\otimes m})$ upper-bounds $\calR_{n,m}^{\mathsf{ULDP}}(\eps,\calP([k]))$. Taking this supremum and letting $\xi\downarrow0$ gives the claimed upper bound on the difference of the minimax risks. Finally, the union bound gives $1-(n)_m/n^m\le\sum_{1\le a<b\le m}\Pr(I_a=I_b)=\binom m2/n$.

\begin{figure*}[t]
\centering
\includegraphics[width=\textwidth]{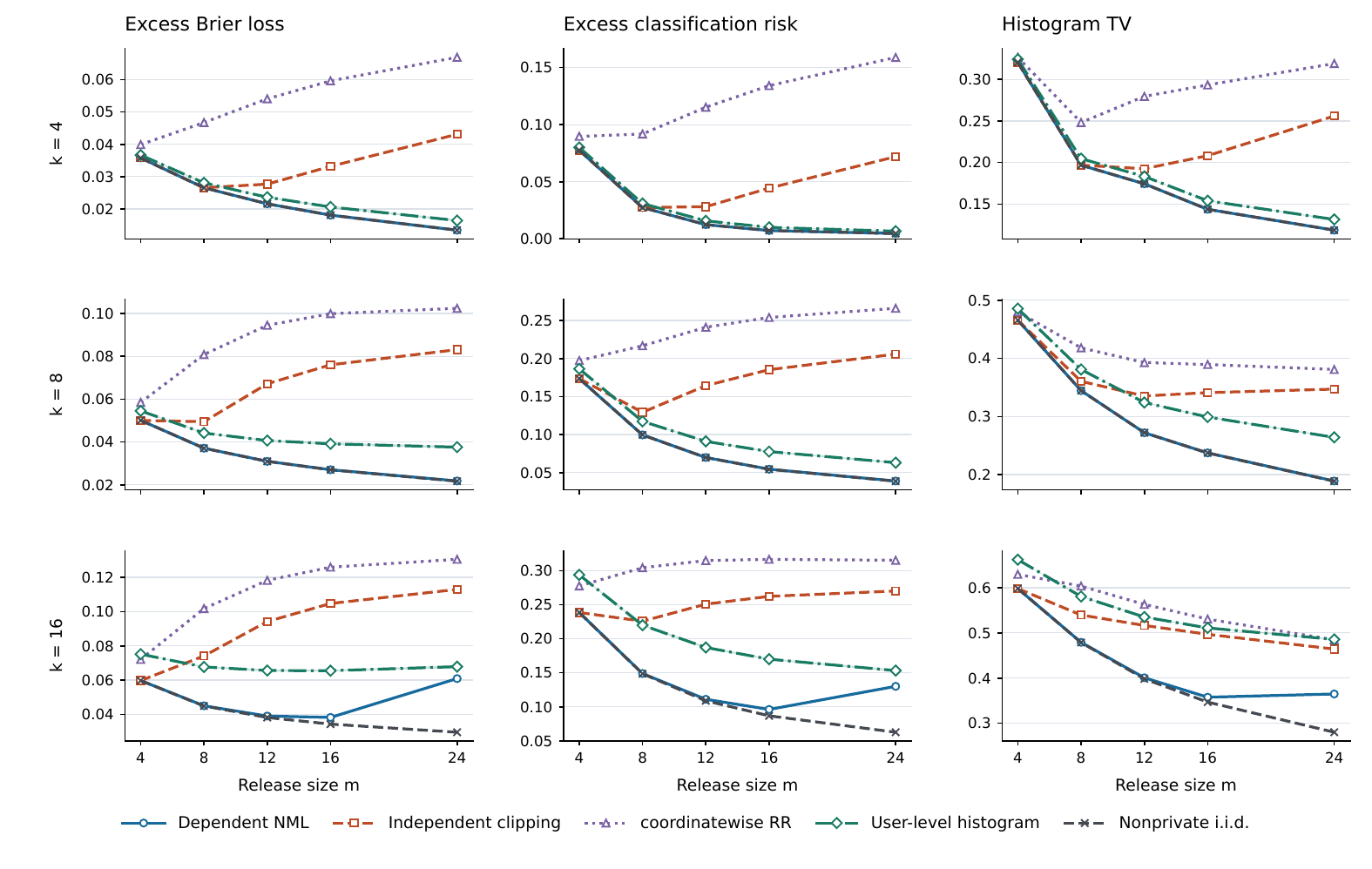}
\caption{Downstream utility on Adult at fixed total privacy budget $\eps=16$, varying the release size $m$. Rows correspond to $k=4,8,16$, and columns report excess Brier loss, excess $0$--$1$ risk, and released-histogram TV error under $P_{\rm ref}$. The input size for the user-level mechanisms $n=10m$. The Laplace histogram uses all $n$ records, and coordinatewise randomized response uses the first $m$. Shading shows pointwise $95\%$ Monte Carlo intervals for the Laplace histogram.}
\label{fig:adult-fixed-epsilon}
\end{figure*}

\section{Omitted Details of Section~\ref{sec:learning-applications}}\label{app:experiment}
\subsection{Linear programs for the binary minimax comparison}

We describe the numerical evaluation of the minimax risk $\calR_m(\eps,\calP([k]))$ on $\calP([2])=\{\operatorname{Ber}(\theta):\theta\in[0,1]\}$. Let $p_\theta(j)\coloneqq\binom mj\theta^j(1-\theta)^{m-j}$, $j\in\{0,\ldots,m\}$, denote the distribution of the number of ones in $m$ i.i.d.\ Bernoulli observations, and write $p_\theta(A)=\sum_{j\in A}p_\theta(j)$ for $A\subseteq\{0,\ldots,m\}$. We set $t=e^\eps$.

Let $q_\theta(j)$ be the output-count distribution of a private $m$-sampler. Pure $\eps$-LDP is equivalent to the existence of a common nonnegative vector $b=(b_0,\ldots,b_m)$ such that $b_j\le q_\theta(j)\le t b_j$ for all $j,\theta$; one may take $b_j=\inf_\theta q_\theta(j)$. Define $b(A)=\sum_{j\in A}b_j$ and the exact binomial-event extrema
$$\ell_A\coloneqq\min_{\theta\in[0,1]}p_\theta(A),\qquad u_A\coloneqq\max_{\theta\in[0,1]}p_\theta(A).$$
The minimax risk is the optimal value of the following \emph{finite} linear program:
$$\begin{aligned}\min_{r,b}\quad&r\\\text{subject to}\quad&b_j\ge0\quad(j=0,\ldots,m),\\&t^{-1}\le\sum_{j=0}^m b_j\le1,\\&b(A)-\ell_A\le r,\quad u_A-tb(A)\le r\\&\hspace{4em}(A\subseteq\{0,\ldots,m\}).\end{aligned}$$
For completeness, the equivalence follows from the following elementary fact: whenever $\sum_jb_j\le1\le t\sum_jb_j$, the minimum TV distance between a probability vector $p$ and a probability vector $q$ satisfying $b_j\le q_j\le t b_j$ is
$$\max\Big\{\sum_j(b_j-p_j)_+,\ \sum_j(p_j-tb_j)_+\Big\}=\max_A\{b(A)-p(A),\ p(A)-tb(A)\}.$$
Indeed, these are the masses that must respectively be added to meet the lower bounds and removed to meet the upper bounds; clipping the coordinates of $p$ and redistributing the remaining mass within the available intervals attains the larger of the two. Taking the supremum over $\theta$ yields exactly the displayed LP constraints. Each $\ell_A$ and $u_A$ is computed by evaluating $p_\theta(A)$ at $\theta=0,1$ and at the real stationary points in $(0,1)$, so no parameter discretization is needed for this LP. 

\subsection{Varying the release size at a fixed privacy budget}
Figure~\ref{fig:adult-fixed-epsilon} fixes the total privacy budget at $\eps=16$ and varies $m\in\{4,8,12,16,24\}$. For the user-level mechanisms, the input size varies as $n=10m$, with histogram perturbation using all $n$ samples and coordinatewise randomized response using only the first $m$. All methods release $m$ samples, and utility is evaluated under the original empirical distribution $P_{\rm ref}$. Unlike nonprivate i.i.d. sampling, increasing $m$ need not improve the utility of a private release, because it also changes the amount of privacy-induced distortion.

For coordinatewise randomized response, each released sample has distribution
$$q_{m,\eps}=\beta_{m,\eps}P_{\rm ref}+(1-\beta_{m,\eps})U_k,\qquad \beta_{m,\eps}=\frac{e^{\eps/m}-1}{e^{\eps/m}+k-1},$$
where $U_k$ is uniform on $[k]$. At fixed $\eps$, $\beta_{m,\eps}$ decreases with $m$, thus the reduction in sampling variability can be outweighed by increasing privacy-induced bias. At $k=4$, its expected excess Brier loss increases from $0.0399$ at $m=4$ to $0.0669$ at $m=24$, whereas the corresponding NML loss decreases from $0.0358$ to $0.0134$. At $k=16$, the NML loss increases from $0.0390$ at $m=12$ to $0.0609$ at $m=24$. For NML, increasing $m$ also increases the normalizing constant $C_{m,k}$ and reduces the weight on draws from $P_{\rm ref}^{\otimes m}$ at fixed $\eps$.
\end{document}

%% file: preamble_arxiv_style.tex
\usepackage[utf8]{inputenc}
\usepackage[T1]{fontenc}
\usepackage{url}
\usepackage{ifthen}
\usepackage{enumitem}
\usepackage{mathrsfs}
\usepackage{tikz}
\usetikzlibrary{arrows.meta,positioning}
\usepackage{bbm}
\usepackage[cmex10]{amsmath}
\usepackage{amssymb,amsthm,mathtools}
\usepackage{mleftright}
\mleftright
\usepackage[dvipsnames]{xcolor}
\usepackage[normalem]{ulem}
\usepackage{graphicx}
\usepackage{booktabs}
\usepackage{algorithm}
\usepackage{algorithmicx}
\usepackage{algpseudocode}
\usepackage{authblk}
\usepackage[font=small,labelsep=colon]{caption}

\newtheorem{theorem}{Theorem}[section]

\newtheorem{proposition}[theorem]{Proposition}
\newtheorem{corollary}[theorem]{Corollary}
\newtheorem{lemma}[theorem]{Lemma}
\newtheorem{definition}[theorem]{Definition}
\newtheorem{example}[theorem]{Example}
\newtheorem{remark}[theorem]{Remark}

\def\eps{\varepsilon}

\def\calD{{\mathcal D}}

\def\calP{{\mathcal P}}
\def\calQ{{\mathcal Q}}

\def\calX{{\mathcal X}}
\def\calY{{\mathcal Y}}
\def\calM{{\mathcal M}}

\def\calR{{\mathcal R}}

\def\sM{{\mathsf M}}

\def\tv{{\mathsf {TV}}}
\def\kl{{\mathsf {KL}}}

\newcommand{\bbE}{\mathbb{E}}
\newcommand{\bbR}{\mathbb{R}}

\newcommand{\bbN}{\mathbb{N}}

\newcommand{\Ber}{\mathsf{Ber}}

\definecolor{DukeBlue}{HTML}{001A57}
\definecolor{DarkRed}{rgb}{0.75, 0.0, 0.0}
\definecolor{DarkGreen}{rgb}{0.0, 0.5, 0.0}

\allowdisplaybreaks